\UseRawInputEncoding
\documentclass[journal=jctcce, manuscript=article, layout=traditional]{achemso}
\setkeys{acs}{articletitle = true}

\usepackage{graphicx}  
\usepackage{subcaption}
\usepackage{float}
\usepackage{booktabs}

\usepackage{enumitem}
\usepackage{multirow}
\usepackage{mdframed}

\usepackage{xr-hyper}
\usepackage{hyperref}
\usepackage{fancyhdr}
\usepackage{parskip}
\usepackage[T1]{fontenc}

\usepackage{bm}        
\usepackage{amsfonts}  
\usepackage{amsmath}   
\usepackage{amssymb}   

\usepackage{xspace}    

\usepackage[version=4]{mhchem}

\usepackage{array}

\usepackage{colortbl}
\usepackage[T1]{fontenc}
\usepackage[utf8]{inputenc}

\usepackage{caption}
\usepackage{subcaption}
\usepackage{physics}
\usepackage{mathtools}
\usepackage{hyperref}
\usepackage{graphicx}
\usepackage{mathrsfs}
\usepackage{booktabs}
\usepackage{multirow}
\usepackage[version=4]{mhchem}
\usepackage{xspace}
\usepackage{lscape}
\usepackage[normalem]{ulem}
\usepackage{amsmath}
\usepackage{newunicodechar}
\newunicodechar{ȩ}{\k{e}}
\usepackage[dvipsnames]{xcolor} 

\usepackage{dcolumn}
\usepackage{siunitx}

\DeclareSIUnit\bohr{\text {\ensuremath {a}}_{0}}
\DeclareSIUnit\ebohr{\text {\ensuremath {e a}}_{0}}
\DeclareSIUnit\hartree{\text {\ensuremath {E}}_{\mathrm {h}}}

\usepackage{breqn}     

\usepackage[version=4]{mhchem}

\newcommand{\dr}{{\mathrm d}^{3}{\mathbf r}}
\newcommand{\rr}{{\mathbf r}}

\newcommand{\rp}{{\mathbf r'}}

\newcommand{\kJpermol}{\ensuremath{{\rm{kJ\,mol}^{-1}}}\xspace}
\newcommand{\kJmol}{\unskip\ensuremath{\,\rm{kJ\,mol}^{-1}}\xspace}

\mathchardef\lt="313C \mathchardef\gt="313E
\newcolumntype{d}[1]{D{.}{.}{#1}}
\newcolumntype{.}{D{.}{.}{-1}}
\newcolumntype{,}{D{,}{,}{2}}

\newcolumntype{L}{>{$}l<{$}}
\newcolumntype{R}{>{$}r<{$}}
\newcolumntype{C}{>{$}c<{$}}

\def\Put(#1,#2)#3{\leavevmode\makebox(0,0){\put(#1,#2){#3}}}

\DeclarePairedDelimiterX\mulliken[2]{(}{)}{#1 \,  \delimsize\vert  \, \mathopen{} #2}

\newcommand{\SAO}{\ensuremath{\mathbf{S}^{\mathrm{A.O.}}}}

\newcommand{\SMO}{\ensuremath{\mathbf{S}^{\mathrm{M.O.}}}}
\newcommand{\SeMO}{\ensuremath{S^{\mathrm{M.O.}}}}
\newcommand{\Nocc}{\ensuremath{N_{\mathrm{occ}}}}

\newcommand{\EHF}[1]{\ensuremath{E_{\mathrm{#1}}^{\mathrm{HF}}}}
\newcommand{\EX}[1]{\ensuremath{E_{\mathrm{#1}}}}

\newcommand{\HX}[1]{\ensuremath{H_{\mathrm{#1}}}}   
\newcommand{\FX}[1]{\ensuremath{F_{\mathrm{#1}}}}   
\newcommand{\WX}[1]{\ensuremath{W_{\mathrm{#1}}}}   

\newcommand{\Lagr}{\mathcal{L}}

\newcommand{\hFAB}{\ensuremath{\hat{\mathcal{F}}_{\mathrm{AB}}}}
\newcommand{\hGammaX}[1]{\ensuremath{\hat{\Gamma}^{\mathrm{#1}}}}
\newcommand{\hGamma}{\ensuremath{\hat{\Gamma}}}
\newcommand{\hGammaA}{\hGammaX{A}}
\newcommand{\hGammaB}{\hGammaX{B}}
\newcommand{\hQRX}[1]{\ensuremath{\hat{Q}_{\bar{\mathrm{#1}}}}}
\newcommand{\hQLX}[1]{\ensuremath{\hat{Q}^{\dagger}_{\bar{\mathrm{#1}}}}}
\newcommand{\hQRA}{\hQRX{B}}
\newcommand{\hQLA}{\hQLX{B}}
\newcommand{\hQRB}{\hQRX{A}}
\newcommand{\hQLB}{\hQLX{A}}
\newcommand{\MQX}[1]{\ensuremath{\mathbf{Q}_{\bar{\mathrm{#1}}}}}
\newcommand{\hUX}[1]{\ensuremath{\hat{U}_{\text{#1}}}}
\newcommand{\hUA}{\hUX{A}}
\newcommand{\hUB}{\hUX{B}}

\newcommand{\OP}[1]{\ensuremath{\hat{\bar{P}}^{\mathrm{#1}}}}

\newcommand{\MFAB}{\ensuremath{\boldsymbol{\mathcal{F}}_{\mathrm{AB}}}}

\newcommand{\MHX}[1]{\ensuremath{\mathbf{H}^{\mathrm{#1}}}}
\newcommand{\MHA}[0]{\MHX{A}}
\newcommand{\MHB}[0]{\MHX{B}}

\newcommand{\MUX}[1]{\ensuremath{\mathbf{U}^{\text{#1}}}}
\newcommand{\MUA}{\MUX{A}}
\newcommand{\MUB}{\MUX{B}}
\newcommand{\MG}{\ensuremath{\boldsymbol{\mathcal{G}}}}
\newcommand{\MeG}{\ensuremath{\mathcal{G}}}
\newcommand{\MVA}{\ensuremath{\mathbf{V}^{\mathrm{A}}}}
\newcommand{\MVB}{\ensuremath{\mathbf{V}^{\mathrm{B}}}}

\newcommand{\MP}[1]{\ensuremath{{\mathbf{P}}^{\mathrm{#1}}}\xspace}
\newcommand{\MPaa}{\MP{AA}}
\newcommand{\MPab}{\MP{AB}}
\newcommand{\MPba}{\MP{BA}}
\newcommand{\MPbb}{\MP{BB}}
\newcommand{\MPsart}{\ensuremath{{\mathbf{P}}}}
\newcommand{\MPsartA}{\MP{A}}
\newcommand{\MPsartB}{\MP{B}}

\newcommand{\MePsart}{\ensuremath{P}\xspace}
\newcommand{\MPiso}[1]{\ensuremath{\bar{\mathbf{P}}^{\mathrm{#1}}}\xspace}
\newcommand{\MPisoA}[0]{\MPiso{A}}
\newcommand{\MPisoB}[0]{\MPiso{B}}

\newcommand{\MS}[1]{\ensuremath{{\mathbf{S}}^{\mathrm{#1}}}\xspace}
\newcommand{\MSaa}{\MS{AA}}
\newcommand{\MSab}{\MS{AB}}

\newcommand{\MD}[1]{\ensuremath{{\mathbf{D}}^{\mathrm{#1}}}\xspace}
\newcommand{\MDaa}{\MD{AA}}

\newcommand{\MDba}{\MD{BA}}

\newcommand{\MDD}{\ensuremath{{\mathbf{D}}}}

\newcommand{\EdefX}[1]{\ensuremath{{\rm E_{\rm def,#1}}}\xspace}

\newcommand{\ELEX}[0]{\ensuremath{{\rm E_{\rm el\text{-}ex}}}\xspace}

\newcommand{\EintSAPT}[1]{\ensuremath{{\rm E_{\rm int}^{(#1)}}}\xspace}

\newcommand{\etal}{\emph{et al.}\xspace}

\newcommand{\waterdimer}[0]{\ce{H2O\cdots H2O}\xspace}
\newcommand{\Fwater}[0]{\ce{F^-\cdots H2O}\xspace}

\newcommand{\mat}[1]{\ensuremath{\mathbf{#1}}\xspace}

\newcommand{\paren}[1]{\left( #1 \right)}
\newcommand{\brac}[1]{\left[ #1 \right]}

\newcommand{\pwisein}{\left\{ \begin{array}{ll}}
\newcommand{\pwiseout}{\end{array}\right.}
\renewcommand{\det}[1]{\mathrm{det}\left( #1 \right)}

\newcommand{\Anti}[0]{\ensuremath{\mathcal{A}}\xspace}

\newcommand{\PsiAB}[0]{\ensuremath{\Psi_{\mathrm{AB}}}\xspace}

\newcommand{\PhiAB}[0]{\ensuremath{\Phi_{\mathrm{AB}}}\xspace}
\newcommand{\PhiA}[0]{\ensuremath{\Phi_{\mathrm{A}}}\xspace}
\newcommand{\PhiB}[0]{\ensuremath{\Phi_{\mathrm{B}}}\xspace}
\newcommand{\PhiX}[1]{\ensuremath{\Phi_{\mathrm{#1}}}\xspace}

\newcommand{\sorb}[1]{\ensuremath{\varphi_{#1}}\xspace}

\newcommand{\A}[0]{\ensuremath{\mathrm{A}}\xspace}
\newcommand{\B}[0]{\ensuremath{\mathrm{B}}\xspace}

\newcommand{\braOket}[3]{\ensuremath{\matrixel{#1}{#2}{#3}}\xspace}
\newcommand{\braOketAA}[3]{\ensuremath{\matrixel{\Anti #1}{#2}{\Anti #3}}\xspace}
\newcommand{\braOketA}[3]{\ensuremath{\matrixel{#1}{#2}{\Anti #3}}\xspace}

\newcommand{\overlapAA}[2]{\ensuremath{\braket{\Anti #1}{\Anti #2}}\xspace}
\newcommand{\overlapA}[2]{\ensuremath{\braket{#1}{\Anti #2}}\xspace}
\newcommand{\expvalnormAA}[2]{\ensuremath{ \frac{\braOketAA{#1}{#2}{#1}} {\overlapAA{#1}{#1}} }\xspace}

\newcommand{\expvalnormA}[2]{\ensuremath{ \frac{\braOketA{#1}{#2}{#1}} {\overlapA{#1}{#1}} }\xspace}

\newcommand{\EAB}[0]{\ensuremath{E_{\mathrm{AB}}}\xspace}

\newcommand{\HAB}[0]{\ensuremath{\hat{H}_{\mathrm{AB}}}\xspace}
\newcommand{\HA}[0]{\ensuremath{\hat{H}_{\mathrm{A}}}\xspace}
\newcommand{\HB}[0]{\ensuremath{\hat{H}_{\mathrm{B}}}\xspace}

\newcommand{\WAB}[0]{\ensuremath{\hat{W}_{\mathrm{AB}}}\xspace}

\newcommand{\VV}[0]{\ensuremath{\hat{V}}\xspace}

\newcommand{\Eint}[1]{\ensuremath{{\rm E^{\mathrm{#1}}_{\mathrm{int}}}}\xspace}

\newcommand{\EIND}[1]{\ensuremath{{\rm E^{\mathrm{(#1)}}_{\mathrm{IND}}}}\xspace}

\newcommand{\deltaHF}[0]{\ensuremath{\delta^{\rm HF}_{\rm int}}\xspace}

\newcommand{\SART}[1]{SART[#1]\xspace}

\newcommand{\DeltaE}[1]{\ensuremath{\Delta {\mathrm E}_{\text{#1}}}\xspace}
\newcommand{\DeltaEA}[0]{\DeltaE{A}}
\newcommand{\DeltaEB}[0]{\DeltaE{B}}

\newcommand{\Deftot}[0]{\ensuremath{{ \rm E_{\rm def}}}\xspace}
\newcommand{\Edef}[0]{\Deftot}

\newcommand{\DeftotA}[0]{\ensuremath{{ \rm E_{\rm def,A}}}\xspace}
\newcommand{\EdefA}[0]{\DeftotA}
\newcommand{\DeftotB}[0]{\ensuremath{{ \rm E_{\rm def,B}}}\xspace}
\newcommand{\EdefB}[0]{\DeftotB}
\newcommand{\Elm}[0]{\ensuremath{{ \rm E_{\rm LM}}}\xspace}

\newcommand{\E}[2]{\ensuremath{{ \rm E_{#1,#2}}}\xspace}

\newcommand{\ELST}[0]{\ensuremath{{\rm E_{\rm elst}}}\xspace}
\newcommand{\EXCH}[0]{\ensuremath{{\rm E_{\rm exch}}}\xspace}
\newcommand{\IND}[0]{\ensuremath{{\rm E_{\rm ind}}}\xspace}
\newcommand{\ELSTit}[1]{\ensuremath{{\rm E_{\rm elst}^{[#1]}}}\xspace}
\newcommand{\EXCHit}[1]{\ensuremath{{\rm E_{\rm exch}^{[#1]}}}\xspace}

\newcommand{\ELSTrel}[0]{\ensuremath{\Delta \rm E_{\rm elst}}\xspace}
\newcommand{\EXCHrel}[0]{\ensuremath{\Delta \rm E_{\rm exch}}\xspace}
\newcommand{\INDrel}[0]{\ensuremath{{\rm E_{\rm rel}}}\xspace}
\newcommand{\Erel}[0]{\INDrel}

\newcommand{\ELSTnorel}[0]{\ELSTit{0}}
\newcommand{\EXCHnorel}[0]{\EXCHit{0}}

\newcommand{\elst}[1]{\ensuremath{{\rm E^{(#1)}_{\rm elst}}}\xspace}
\newcommand{\exch}[1]{\ensuremath{{\rm E^{(#1)}_{\rm exch}}}\xspace}

\newcommand{\PAB}{\ensuremath{\mathcal{P}}}

\newcommand{\Eh}[0]{\ensuremath{{\rm E_h}}\xspace}
\newcommand{\mEh}[0]{\ensuremath{{\rm mE_h}}\xspace}

\newif\ifreviewfinal
\reviewfinalfalse
\ifreviewfinal
  
  \DeclareRobustCommand{\rvdel}[1]{}
  \DeclareRobustCommand{\rvdelm}[1]{}

  \DeclareRobustCommand{\rvnote}[1]{}
\else
  
  \DeclareRobustCommand{\rvdel}[1]{{\color{Gray}\sout{#1}}}
  \DeclareRobustCommand{\rvdelm}[1]{{\color{Gray}$\llbracket$\,\textsf{\scriptsize del:}\,#1\,$\rrbracket$}}

  \DeclareRobustCommand{\rvnote}[1]{{\color{OliveGreen}\sffamily\small[$\blacktriangleright$\,Review: #1]}}
\fi
\providecommand{\llbracket}{[\![}
\providecommand{\rrbracket}{]\!]}

\title{Symmetry-Adapted Relaxation Theory (SART): A Density-Matrix formulation}

\author{Edoardo Vanich}
\affiliation{Sorbonne Universit\'e, Laboratoire de Chimie Théorique, UMR 7616 CNRS, 75005 Paris, France}
\author{Humahuti Dihingia}
\affiliation{Institute of Physics, Faculty of Physics, Astronomy and Informatics, Nicolaus Copernicus University in Toru\'n, Grudzi\k{a}dzka 5/7, 87-100 Toru\'n, Poland}
\author{Bartosz Tyrcha}
\affiliation{Institute of Physics, Faculty of Physics, Astronomy and Informatics, Nicolaus Copernicus University in Toru\'n, Grudzi\k{a}dzka 5/7, 87-100 Toru\'n, Poland}

\author{Konrad Patkowski}
\affiliation{Department of Chemistry and Biochemistry, Auburn University, Auburn, Alabama 36849, USA}

\author{Piotr S \.Zuchowski }
\email{pzuch@fizyka.umk.pl}
\affiliation{Institute of Physics, Faculty of Physics, Astronomy and Informatics, Nicolaus Copernicus University in Toru\'n, Grudzi\k{a}dzka 5/7, 87-100 Toru\'n, Poland}
\author{Alston J. Misquitta}
\affiliation {\it Department of Physics and Astronomy, Queen Mary University of London, London, United Kingdom, E1 4NS}
\email{a.j.misquitta@qmul.ac.uk}

\author{Jean-Philip Piquemal}
\affiliation{Sorbonne Universit\'e, Laboratoire de Chimie Théorique, UMR 7616 CNRS, 75005 Paris, France}
\email{jean-philip.piquemal@sorbonne-universite.fr}

\date{\today}

\begin{document}

\begin{tocentry}
    \centering
\end{tocentry}

\begin{abstract}
We present a complete reformulation of Symmetry-Adapted Relaxation Theory (SART) based on an exact density-matrix embedding strategy (DM) at the Hartree–Fock level. 
As a variational and non-perturbative framework, SART relaxes each monomer wavefunction self-consistently within the exact electrostatic and exchange Hartree–Fock potential of its partner. 
In this formulation, monomers are solved independently using a non-orthogonal projected Fock equation, yet the converged interaction energy matches the supermolecular Hartree–Fock limit.  The DM derivation complements the original second-quantization (SQ) approach, retaining convergence at short intermolecular distances where the SQ formulation fails to converge. 
Across all potential energy curves tested, DM-SART reproduces the supermolecular Hartree–Fock interaction energy to within $0.1\ \kJmol$. 
This includes challenging cases such as \ce{H3B\cdots NH3}, where induction beyond the second order exceeds $100\ \kJmol$ in the short range, and the formation of a covalent bond in \ce{H- + OH+ -> H2O}, where exchange-induction nearly cancels the second order induction and the binding is driven entirely by higher-order induction terms. 
Finally, we show that the fully self-consistent scheme (efficient for weakly interacting systems), the diagonal scheme (robust under strong orbital overlap), and the DM and SQ formulations all yield identical total interaction and induction energies. 
However, their individual energy components can differ because the variational principle uniquely defines only the occupied space of the supersystem, leaving its partition into monomer subspaces non-unique.
The partition-invariant induction energy gives infinite order induction along with fully relaxed orbitals that remain assigned to the monomers.

\end{abstract}


\section{Introduction}
\label{sec:intro}

The accurate quantum chemical evaluation of intermolecular interaction energies underpins our understanding of molecular recognition, self-assembly and condensed-phase properties\cite{stone2013theory,sherrill2010frontiers}. 
Supermolecular approaches obtain the interaction energy as the difference between the energy of the complex and those of its constituents; they can be accurate but do not represent the interaction in terms of physical components and are affected by the basis set superposition error (BSSE)\cite{boys1970calculation}. 
Energy Decomposition Analysis (EDA) schemes\cite{kitaura1976new,ziegler1977calculation,bickelhaupt2000kohn,mo2000energy,piquemal2005csov,khaliullin2007unravelling,reinhardt2008fragment,mo2011energy,mao2021intermolecular} partition the total energy a posteriori into chemically intuitive contributions.

Symmetry-Adapted Perturbation Theory (SAPT)\cite{jeziorski1994perturbation,patkowski2020recent} instead computes the interaction energy directly as a sum of electrostatic, exchange, induction and dispersion contributions, but its induction series converges slowly, or diverges, for strong non-covalent interactions\cite{patkowski2006third}. 
A natural way to include induction to all orders while keeping the monomers as separate subsystems is embedding: each monomer is described quantum mechanically in a potential that represents its partners, and monomers and potentials are updated until they are mutually consistent\cite{jacob2014subsystem,loco2021atomistic}. 
Alternatively, Symmetry-Adapted Relaxation Theory (SART)\cite{dihingia2026symmetry} has been recently introduced and belongs to the same class of methods.  
Embedding methods must treat polarization and Pauli repulsion consistently\cite{loco2021atomistic} as with a purely electrostatic embedding potential nothing would prevent the electron density of one monomer from collapsing onto the other. 
This over-polarization (electron spill-out onto the point charges) is the quantum-mechanical counterpart of the polarization catastrophe of point-polarizable models, and explicitly including exchange repulsion prevents this collapse.

Existing methodologies address this requirement through various formalisms. For instance, Frozen-Density Embedding Theory (FDET)\cite{wesolowski1993frozen,jacob2014subsystem} introduces a non-additive kinetic energy term of unknown exact form, meaning approximate functionals frequently fail to fully capture Pauli repulsion. Projection-based embedding\cite{manby2012simple,goodpaster2014accurate} enforces orthogonality between the subsystems, which compromises the notion of independent monomers. 
Instead, Block-localized methods such as Stoll's \etal locally projected equations\cite{stoll1980use}, SCF-MI\cite{gianinetti1996modification,gianinetti1998extension} (Self Consistent Field for Molecular Interactions) and its projection-operator formulation\cite{nagata2001basis}, absolutely localized molecular orbitals (ALMO)\cite{khaliullin2006efficient} and the block-localized wavefunction (BLW)\cite{mo1998theoretical}, restrict the variational space, expanding the orbitals of each fragment in its own basis functions. 
This removes the BSSE \emph{a priori} and excludes charge transfer in the sense used by these methods, since the occupied orbitals of one fragment cannot mix with the virtual orbitals of the other, although only approximately and in a basis-dependent way\cite{lao2016energy}. 
BLW also underlies the ansatz of the X-Pol potential method and its extensions\cite{gao1997toward,xie2007design,cembran2010interfragment,gao2010generalized}. 
In that context, the SART equations have the form of the locally projected equations of Stoll \etal, but are solved in the full dimer basis: the variational space is that of supermolecular Hartree--Fock, and the induction energy, including the part that block-localized methods assign to charge transfer, is obtained variationally and to infinite order (Section~\ref{sec:scfmi}).

Other approaches modify the treatment of induction within SAPT. 
XSAPT\cite{lao2015accurate} polarizes each monomer self-consistently by point charges representing its partners and reduces overpolarization through monomer-centred basis sets, a protection that is lost as the basis approaches completeness.
Additionally, using monomer basis sets necessarily means that charge-delocalization (charge-transfer) is mostly missing in XSAPT, and the dispersion energy is likely to be underestimated.
ZI-SAPT\cite{adams_two_2002} includes the electric field of the partner in the zeroth-order Hamiltonian, regularizes its singularities and treats the remainder of the interaction perturbatively.

In this work we advance Symmetry-Adapted Relaxation Theory at the Hartree--Fock level, \SART{HF}\cite{dihingia2026symmetry}, a variational, non-perturbative embedding framework that treats polarization and exchange consistently. 
Each monomer is relaxed iteratively in the full electrostatic and exchange Hartree--Fock potential of its partner. 
Like ZI-SAPT, SART relaxes each monomer in the field of its partner, but it prevents overpolarization through the exchange terms of the embedding potential, which follow from the antisymmetry of the wavefunction, rather than by an empirical regularization of the attractive singularities of the electrostatic potential\cite{adams_two_2002}. 
The interaction energy is obtained without optimizing the wavefunction of the complex as a whole because of the way the embedding potential is defined: it is derived from the stationarity of the energy of the antisymmetrized product of the monomer wavefunctions (Section~\ref{sec:embedding_potential}), it contains the full Hartree--Fock electrostatic and exchange interaction with the partner, and it enforces the Pauli principle through oblique non-orthogonal) projectors rather than through orthogonalization of the orbitals of the two monomers. 
The wavefunction of the complex is the antisymmetrized product of the embedded monomer wavefunctions, whose orbitals remain assigned to the monomers, and at convergence its energy is the supermolecular Hartree--Fock energy: the embedding is exact at this level of theory. 
Projection-based embedding is also exact when both subsystems are treated at the same level\cite{manby2012simple}, but in its basic form it takes the environment from a prior calculation on the whole system and keeps it frozen, and its subsystems are usually kept orthogonal; in SART both monomers are relaxed, starting from the isolated monomers, and their orbitals are not orthogonalized to each other, thereby retaining monomer identity.

This self-consistent procedure is analogous in structure to the variational embedding formalism of polarizable QM/MM and polarizable solvent models\cite{loco2016qm,lipparini2015polarizable,nottoli2020general}, and related in spirit to the iterative schemes of Jeziorski\cite{jeziorski1976first} and to DFT-based Pauli-blockade treatments\cite{rajchel2010density}. 
The orbitals of different monomers are not orthogonalized to each other: an orthogonalization would mix them and remove the assignment of each orbital to a monomer, on which the energy components rest. 

Non-orthogonal monomer orbitals are also the starting point of SAPT, so that the relaxed SART orbitals can serve as the reference for a SAPT-like treatment of dispersion and induction--dispersion coupling\cite{dihingia2026symmetry}, which is not the subject of this paper. 
The main motivation for SART is that it captures induction --- both polarization and charge delocalization, also known as charge transfer\cite{misquitta_charge_2013} --- to infinite order in the interaction operator without recourse to a supermolecular formalism, which has not been possible hitherto within SAPT.
Importantly, this is done with orbitals that remain assigned to the monomers. 
In the case of SART based on Hartree--Fock, \SART{HF}, this induction energy is $\EIND{20}+\deltaHF$ (Section~\ref{sec:eda}).
SART adds a set of relaxed, non-orthogonal monomer orbitals that are continuously connected to the isolated monomers; these can serve as the reference of a SAPT-like treatment of dispersion.

SART also shares two features with supermolecular methods. 
First, it is not restricted to weakly bound systems: besides the examples of Paper~I\cite{dihingia2026symmetry}, we consider strongly charge-delocalized complexes and the formation of a chemical bond, \ce{H^- + OH^+ -> H2O} (Section~\ref{sec:results_chemical_bonding}). 
In this system the second-order SAPT(0) induction energy is almost canceled by exchange-induction, the dispersion-less SAPT(0) interaction energy without $\deltaHF$ is repulsive at the minimum, and all of the binding comes from induction beyond second order; \SART{HF} reproduces the supermolecular Hartree--Fock curve while solving only monomer equations. Second, SART is many-body in nature: the DM working equations hold for any number of monomers (Section~\ref{sec:nmonomers}), although the applications in this paper are to dimers.

Paper~I\cite{dihingia2026symmetry} formulated SART in second quantization (SQ-SART). 
Here we derive an equivalent formulation in terms of the one-particle density matrix (DM-SART), in the spirit of the density-matrix treatment of the SAPT exchange corrections\cite{moszynski1994many}, for three reasons. 
(i) Densities and density matrices are the natural variables of Kohn--Sham DFT and of correlated methods, so the DM formulation is the starting point for extending SART beyond Hartree--Fock monomers. 
(ii) The working equations depend on the monomers only through the biorthogonal density matrix of the complex and its monomer components, and extend to $N$ monomers by replacing the two-fragment metric with its $N$-fragment counterpart (Section~\ref{sec:nmonomers} and Appendix~\ref{app:stationarity}). 
(iii) They are Hartree--Fock equations written in the biorthogonal basis of the occupied space of the complex, which relates SART to SCF-MI and related methods, and identifies the origin of the non-uniqueness of its energy components. A formal comparison of the two formulations is given in the Supporting Information.

Section~\ref{sec:theory} derives the DM-SART working equations, relates them to block-localized methods, extends them to more than two monomers and defines the energy components. Section~\ref{sec:results} compares DM- and SQ-SART on \waterdimer and \Fwater and applies DM-SART to \ce{H3B\cdots NH3}, \ce{HCl\cdots NH3} and \ce{H^-\cdots OH^+}. Section~\ref{sec:discussion} discusses the non-uniqueness of the energy components, and Section~\ref{sec:conclusions} concludes.

\section{Theoretical formulation of \SART{HF}}
\label{sec:theory}

Here we derive the density-matrix (DM) formulation of \SART{HF}. When needed, the prefixes DM- and SQ- denote the density-matrix and second-quantized formulations. From the SART ansatz we obtain the one-particle density matrix of the complex and its biorthogonal monomer components (Section~\ref{sec:density_1RDM}), write the energy as a functional of them and separate it exactly into monomer, Landshoff--Murrell and electrostatic--exchange contributions (Sections~\ref{sec:energy} and \ref{sec:LM_role}). The SART equations follow from the stationarity of this functional with respect to the MO coefficients of each monomer (Section~\ref{sec:potential}) and an equivalent derivation with respect to the spin-orbitals is given in Section S5 of the Supporting Information. We then close with the solution of the equations and the energy components (Section~\ref{sec:iterative_eda}).

\subsection{Density and Density Matrix in the SART Framework}
\label{sec:density_1RDM}

\subsubsection{One-particle density and reduced density matrix}
\label{sec:rho}

As in SAPT\cite{jeziorski1994perturbation}, we describe the \ce{A\cdots B}
complex by the antisymmetrized product
\begin{equation}
    \PsiAB = \Anti\,\PhiAB, \qquad \PhiAB = \PhiA\,\PhiB,
\end{equation}
where $\PhiA=\sorb{a_1}(1)\cdots\sorb{a_{N_\A}}(N_\A)$ and
$\PhiB=\sorb{b_1}(N_\A+1)\cdots\sorb{b_{N_\B}}(\Nocc)$ are Hartree products of
the occupied spin-orbitals of the monomers, with electrons $1,\dots,N_\A$
assigned to A and $N_\A+1,\dots,\Nocc$ to B, and $\Anti$ is the antisymmetrizer
of the complex, normalized so that it is Hermitian and idempotent,
$\Anti^2=\Anti$ (Eq. (S3) of the Supporting
Information). Within each monomer the orbitals are orthonormal,
$\braket{a}{a'}=\delta_{aa'}$ and $\braket{b}{b'}=\delta_{bb'}$, while the
inter-monomer overlaps $\braket{a}{b}$ are left unconstrained, so that each
orbital remains assigned to its monomer. The occupied orbitals of the complex
therefore form a non-orthogonal set, which is conveniently handled through its
biorthogonal dual basis (Appendix~\ref{app:dual_space}).

The electron density is the expectation value of
$\hat{\rho}(\rr)=\sum_i\delta(\rr_i-\rr)$, where $i$ runs over all electrons of
the complex. Since $\hat{\rho}$ is symmetric in the electrons and $\Anti$ is Hermitian and
idempotent, the antisymmetrizer can be moved to the ket  (Eq. (S55) of the Supporting Information), and the generalized
Slater rules of Appendix~\ref{app:integrals} give
\begin{align}
    \rho(\rr) &= \expvalnormAA{\PhiAB}{\hat{\rho}(\rr)}
                  = \expvalnormA{\PhiAB}{\hat{\rho}(\rr)} \nonumber \\
            &= \sum_{r,s} D_{rs}\,\sorb{r}(\rr)\,\sorb{s}^*(\rr)
            = \Gamma(\rr,\rr),
    \label{eq:rho_from_gamma}
\end{align}
where $\MDD=(\SMO)^{-1}$ is the inverse of the overlap matrix of the occupied
orbitals of both monomers, and
$\Gamma(\rr,\rp)=\sum_{r,s}D_{rs}\sorb{r}(\rr)\sorb{s}^*(\rp)$ is the kernel of
the one-particle reduced density matrix (1-RDM). The 1-RDM operator and its
contravariant representation in the AO basis (Appendix~\ref{app:covariant}; Section S3 of the Supporting Information), obtained from the LCAO expansion
$\sorb{r}(\rr)=\sum_\mu \chi_\mu(\rr) C_{\mu r}$, are
\begin{equation}
    \hGamma = \sum_{r,s}\ket{\sorb{r}} D_{rs} \bra{\sorb{s}},
    \qquad
    \MPsart = \mat{C} \MDD \mat{C}^{T},
    \label{eq:gamma_op}
\end{equation}
where $\mat{C}=\brac{\mat{A}\;|\;\mat{B}}$ collects the occupied MO coefficients of both
monomers and the orbitals are real throughout. The appearance of $\MDD$ rather than the identity is the hallmark of
the non-orthogonal framework: it makes $\hGamma$ idempotent,
$\hGamma^2=\hGamma$, i.e.\ the projector onto the occupied space, with
$\mathrm{Tr}\,\hGamma=\int\rho(\rr)\,\dr=\Nocc$, for any inter-monomer overlap.

Two features of Eq.~\eqref{eq:gamma_op} are used throughout. First, $\hGamma$ depends on the orbitals only through the subspace that they span: it is the orthogonal projector onto the occupied space of the complex. The energy is therefore a function on the manifold of $\Nocc$-dimensional subspaces of the one-particle space (a Grassmann manifold), as in Hartree--Fock theory, and the monomer orbitals are a non-orthogonal frame for a point of it. Second, in a non-orthogonal frame the expansion coefficients of a vector of the occupied space are given by the dual orbitals $\ket{\tilde{\varphi}_r}=\sum_s\ket{\varphi_s}D_{sr}$, which satisfy $\braket{\varphi_r}{\tilde{\varphi}_s}=\delta_{rs}$ (Eqs.~\eqref{app:eq:dual_ket} and \eqref{app:eq:two_expansions}).. 

We adopt the dimer-centred basis set (DCBS): the orbitals of both monomers are expanded in the $N_{\mathrm{bas}}$ atomic orbitals of the complex, and $\mat{C}=\brac{\mat{A}\;|\;\mat{B}}$ is the column-wise concatenation of the occupied coefficient blocks of A and B, of dimensions $N_{\mathrm{bas}}\times N_{\text{A}}^{\text{occ}}$ and $N_{\mathrm{bas}}\times N_{\text{B}}^{\text{occ}}$.
Both A and B blocks span the full dimer basis, the only constraint being orthonormality within each monomer.

\subsubsection{Monomer pseudo-densities and pseudo-density matrices}
\label{sec:monomer_density}

Partitioning $\MDD$ into the A and B subspaces, the density matrix decomposes into four $N_{\mathrm{bas}}\times N_{\mathrm{bas}}$ contributions that \emph{add} in the common AO space:
\begin{equation}
    \MPsart = \MPaa + \MPab + \MPba + \MPbb
    = \mathbf{AD}^{AA}\mathbf{A}^T + \mathbf{AD}^{AB}\mathbf{B}^T
    + \mathbf{BD}^{BA}\mathbf{A}^T + \mathbf{BD}^{BB}\mathbf{B}^T .
    \label{eq:Ptilde_blocks}
\end{equation}
In a monomer-centred basis set (MCBS) the four blocks have different dimensions and are assembled as a $2\times2$ supermatrix rather than summed (Section S2.1 of the Supporting Information). We use the DCBS throughout, because it retains the full variational freedom of the dimer basis (Section~\ref{sec:scfmi}) and allows for a direct comparison with the supermolecular Hartree--Fock reference. 
When the inter-monomer overlap vanishes, $\MDD\to\mathbf{I}$, the off-diagonal blocks, $\MDD^{AB}$ and $\MDD^{BA}$ go to 0 and the diagonal ones $\MDD^{AA}$ and $\MDD^{BB}$ reduce to the identity, therefore the monomer density matrices become the \emph{orthogonal} monomer density matrices
\begin{equation}
    \MPisoA = \mathbf{A}\mathbf{A}^T, \qquad \MPisoB = \mathbf{B}\mathbf{B}^T ,
    \label{eq:P_iso}
\end{equation}
Within the dimer, we can instead define monomer pseudo-densities as
\begin{equation}
    \rho_A(\mathbf{r}) = \sum_{\mu\nu}\paren{\MPaa+\MPba}_{\mu\nu}
    \chi_\nu(\mathbf{r})\chi_\mu^*(\mathbf{r}),
    \qquad
    \rho_B(\mathbf{r}) = \sum_{\mu\nu}\paren{\MPbb+\MPab}_{\mu\nu}
    \chi_\nu(\mathbf{r})\chi_\mu^*(\mathbf{r}),
    \label{eq:rho_mono}
\end{equation}
which integrate to $N_A$ and $N_B$: the mixed components $\MPsart^{AB}$ and $\MPsart^{BA}$ are the correction that restores integer electron counts in the biorthogonal metric of the dimer (Section S2.2 of the Supporting Information). We therefore call
\begin{equation}
   \MPsartA = \MPaa + \MPba ,
    \qquad
   \MPsartB = \MPbb + \MPab
    \label{eq:P_mono}
\end{equation}
the \emph{biorthogonal} (Section~\ref{sec:rho}) \emph{monomer pseudo-density matrices}, since they pair each orbital of a monomer with its dual (Eq.~\eqref{eq:Gamma_mono} below). They reduce to Eq.~\eqref{eq:P_iso} when $\MDD=\mathbf{I}$ and appear throughout the working equations. In operator form they are:
\begin{equation}
    \hGammaB=\sum_{b}\sum_{r}\ket{r}D_{rb}\bra{b} = \sum_{b} \ket{\tilde{b}}\bra{b},
    \qquad
    \hGammaA = \sum_{a}\sum_{r}\ket{r}D_{ra}\bra{a} = \sum_{a} \ket{\tilde{a}}\bra{a} 
    \label{eq:Gamma_mono}
\end{equation}
Here $\hGammaX{X}$ is the operator form of the \emph{biorthogonal monomer pseudo-density matrix} $\MPsart^{X}$, it is idempotent but \emph{not Hermitian} (Appendix~\ref{app:projectors}), i.e. it doesn't represent a true density of X, hence the name \emph{pseudo-density}. The partition of the density matrix into A and B is a gauge freedom of the method (Section~\ref{sec:scfmi} and Appendix~\ref{app:stationarity}).

\paragraph{$N$-representability.}
\label{sec:Nrep}
Note that in our formalism $\hGamma$ is Hermitian, positive semidefinite, idempotent, $\hGamma^2=\hGamma$, and of trace $\Nocc$ (proofs in Section S2.2 of the Supporting Information). It therefore represents a genuine single-determinant state, which is a prerequisite both for a future Kohn--Sham embedding in SART[DFT] and for a particle--hole excitation space in post-HF extensions of SART.

\subsection{SART[HF] Energy Expression}
\label{sec:energy}
\label{sec:energy_expectation}
\label{sec:energy_DM}
\label{sec:energy_composition}

The Hamiltonian of the complex is $\HAB=\HA+\HB+\VV$, where $\HX{X}$ is the Hamiltonian of monomer $X$ and $\VV$ the intermolecular interaction operator.\\
Its expectation value over $\PsiAB$
\begin{equation}
    \EAB
    = \frac{\braOket{\PsiAB}{\HAB}{\PsiAB}}{\braket{\PsiAB}{\PsiAB}}
    = \frac{\braOket{\PhiAB}{\HAB\Anti}{\PhiAB}}{\braOket{\PhiAB}{\Anti}{\PhiAB}},
    \qquad
    \braOket{\PhiAB}{\Anti}{\PhiAB}=\frac{\det\SMO}{\Nocc!},
    \label{eq:EAB_expectation}
\end{equation}
is evaluated with the generalized Slater rules (Appendix~\ref{app:integrals}; orbital form in Eq. (S41)  of the Supporting Information). In the AO basis it takes the trace form
\begin{equation}
    \EAB = \tr\brac{\MPsart\,\MHX{AB\brac{\MPsart}} } + \WAB + W_{A} + W_{B} ,
    \qquad
    \MHX{AB}\brac{\MPsart} = \MUA + \MUB + \mathbf{T} + \frac{1}{2}\MG[\MPsart],
    \label{eq:energy_trace}
\end{equation}
where $\mathbf{T}$ is the kinetic-energy matrix, $\MUX{X}$ the nuclear attraction of monomer X, $\WAB$ the inter-monomer nuclear repulsion, $W_A$ and $W_B$ are the intra-monomer nuclear repulsions and $\MG[\MPsart]$ is the matrix of two-electron integrals (Coulomb minus exchange), which in the spin-orbital convention used throughout has elements: 
\begin{dmath}
    \MeG[\MPsart]_{\mu\nu}=\sum_{\lambda\sigma}\brac{\mulliken{\mu\nu}{\sigma\lambda}-\mulliken{\mu\lambda}{\sigma\nu}}\MePsart_{\lambda\sigma}.
    \label{eq:G_op}
\end{dmath} 
$\EAB$ is therefore equal to the total energy of the complex. Inserting $\MPsart=\MPsartA+\MPsartB$ and using $\tr\brac{\MPsartA\MG[\MPsartB]}=\tr\brac{\MPsartB\MG[\MPsartA]}$,
\begin{align}
    \EAB
    &= \tr\brac{\MPsartA\MHA[\MPsartA]} + \tr\brac{\MPsartB\MHB[\MPsartB]}
    \nonumber\\
    &\quad + \tr\brac{\MPsartA\MVB[\MPsartB]} + \tr\brac{\MPsartB\MVA[\MPsartA]} + W_{\rm tot}
    \label{eq:energy_blocks}
\end{align}
with $W_{\rm tot} = \WAB + W_A + W_B$, $\MHX{X}[\mathbf{M}] = \MUX{X} + \mathbf{T} + \frac{1}{2}\MG[\mathbf{M}]$ and $\mathbf{V}^{\mathrm{X}}[\mathbf{M}] = \MUX{X} + \frac{1}{2}\MG[\mathbf{M}]$ where X is a generic monomer and $\mathbf{M}$ a generic matrix. \\
The first line of Eq.~\eqref{eq:energy_blocks} contains the expectation values of the monomer Hamiltonians, each evaluated with the biorthogonal pseudo-density matrix of its monomer, and the second that of the interaction operator, in which the electrons of each monomer feel the nuclear attraction and the Coulomb and exchange field of the partner. Over an antisymmetrized wavefunction, this assignment of energy to intramonomer and intermolecular terms is a convention (Section~\ref{sec:LM_role}).
The operators are those of standard Hartree--Fock theory: what changes is the density matrix with which they are evaluated. 
Adding and subtracting the monomer energies evaluated with the orthogonal density matrices \ref{eq:P_iso}, $\EHF{X}[\MPiso{X}]=\tr\brac{\MPiso{X}\MHX{X}[\MPiso{X}]} + W_X$, the energy separates without approximation into
\begin{equation}
    \EAB
    = \EHF{A}[\MPisoA] + \EHF{B}[\MPisoB] + \E{LM}{A} + \E{LM}{B} + \ELEX ,
    \label{eq:energy_split}
\end{equation}
where
\begin{align}
    \E{LM}{X} &= \tr\brac{\MPsart^{\mathrm{X}}\MHX{X}[\MPsart^{\mathrm{X}}]} - \tr\brac{\MPiso{X}\MHX{X}[\MPiso{X}]},
    \label{eq:LM_origin}\\
    \ELEX &= \tr\brac{\MPsartA\MVB[\MPsartB]} + \tr\brac{\MPsartB\MVA[\MPsartA]} + \WAB
    \label{eq:elex_def}
\end{align}
are the Landshoff--Murrell (LM) terms (Section~\ref{sec:LM_role}) and the electrostatic--exchange energy, whose orbital form for single determinants is known\cite{jeziorski1976first,schaffer2012intermolecular} (see Eq.(S42) of the Supporting Information).

\subsection{The Landshoff--Murrell Terms}
\label{sec:LM_role}

For an isolated monomer $\MDD=\mathbf{I}$, and standard Hartree--Fock codes
evaluate the monomer energy with the orthogonal density matrix $\MPisoA$. In the
dimer, the appropriate object is the pseudo-density matrix
$\MPsartA=\MPaa+\MPba$, and $\E{LM}{A}$ of Eq.~\eqref{eq:LM_origin} is the
difference between the monomer energy evaluated with these two density matrices
(orbital form in Eq.(S43) of the Supporting Information).
In operator form, it is the Hartree--Fock energy functional of monomer A
evaluated with the monomer component $\hGammaA=\sum_a\ket{\tilde{a}}\bra{a}$ of
the 1-RDM, an oblique projector (Appendix~\ref{app:projectors}), minus the same
functional evaluated with the orthogonal projector $\OP{A}=\sum_a\ket{a}\bra{a}$
of the isolated monomer.

With the M\o ller--Plesset partition of the monomer Hamiltonian,
$\HX{X}=\FX{X}+\WX{X}$, where $\FX{X}$ is the Fock operator of monomer X built
from its current orbitals, i.e.\ from $\MPiso{X}$, and $\WX{X}=\HX{X}-\FX{X}$ is
the fluctuation potential, $\E{LM}{X}$ splits into the two contributions that
give the LM terms their name: a Landshoff term, the contribution of $\FX{X}$,
and a Murrell term, the contribution of $\WX{X}$,
\begin{equation}
    \E{LM}{X}=\E{L}{X}+\E{M}{X},
    \qquad
    \E{L}{X}=\tr\brac{\paren{\MP{X}-\MPiso{X}}\mathbf{F}^{\mathrm{X}}},
    \label{eq:LM_split}
\end{equation}
where $\mathbf{F}^{\mathrm{X}}$ is the AO matrix of $\FX{X}$. Each term is
defined, like $\E{LM}{X}$, as the expectation value of its operator over the
antisymmetrized product minus that over the monomer determinant
(Eqs.(S37)--(S38) of the
Supporting Information).

\paragraph{Origin.}
The LM terms are part of the energy of antisymmetrization. At fixed orbitals,
the product of the two monomer determinants, without intermolecular
antisymmetrization, has energy $\EHF{A}[\MPisoA]+\EHF{B}[\MPisoB]+\ELST$, with
$\ELST$ the electrostatic energy of Eq.~\eqref{eq:E_elst}. By
Eq.~\eqref{eq:energy_split}, antisymmetrizing the product adds
\begin{equation}
    \EAB-\paren{\EHF{A}[\MPisoA]+\EHF{B}[\MPisoB]+\ELST}
    = \EXCH + \E{LM}{A} + \E{LM}{B} ,
    \label{eq:pauli_split}
\end{equation}
where $\EXCH=\ELEX-\ELST$ is the part of this energy carried by $\VV$, and the
LM terms are the part carried by $\HA$ and $\HB$. Like $\EXCH$, the LM terms
vanish when the orbitals of A and B do not overlap, where $\MDD=\mathbf{I}$, and
they are not specific to SART: in SAPT, the difference between the
Heitler--London and the first-order energies of determinantal wavefunctions is
$\Elm$ evaluated with the isolated-monomer orbitals, that is, its value at the
zeroth SART update\cite{jeziorski1976first}. At that update the Landshoff term
vanishes, because the isolated-monomer orbitals solve the monomer Hartree--Fock
equations: $\hat{f}_A$ maps the occupied space of A onto itself and, since
$\SMO\MDD=\mathbf{I}$,
$\sum_{a}\sum_{r}\braOket{a}{\hat{f}_A}{r}D_{ra}=\sum_{a}\braOket{a}{\hat{f}_A}{a}$.
Once the orbitals relax in the embedding potential, they are no longer
eigenfunctions of their own Fock operator, and the Landshoff term becomes
nonzero. The Murrell term is nonzero already at the zeroth update, but small, of
fourth order in the overlap. Both terms grow as the orbitals relax and the
overlap increases (Section~\ref{sec:results}). Since $\E{LM}{X}$ enters the
deformation energy (Section~\ref{sec:eda}), it contributes to the interaction
energy, although it contains no matrix element of $\VV$.

\paragraph{Dependence on the partition.}
How the energy of antisymmetrization is shared between $\EXCH$ and the LM terms
is not fixed by $\PsiAB$. The antisymmetrizer can be written as
$\Anti\propto\Anti_{\A}\Anti_{\B}(1+\PAB)$, where $\Anti_{\A}$ and $\Anti_{\B}$
permute the electrons within each monomer and $\PAB$ collects, with their signs,
the permutations that exchange electrons between A and B
(Eq.(S4) of the Supporting Information).
Since $\HAB$ is symmetric under all permutations of the electrons,
$[\HA+\HB,\PAB]=-[\VV,\PAB]$: neither $\HA+\HB$ nor $\VV$ commutes with $\PAB$,
so the antisymmetrizer cannot be moved past them as for $\hat{\rho}$ in
Section~\ref{sec:rho},, and their expectation
values with $\Anti$ on the ket depend on the reference product $\PhiA\PhiB$, not
only on $\PsiAB$. Partitions of the occupied space that give the same $\PsiAB$
(Appendix~\ref{app:stationarity}) therefore share the total energy but
distribute it differently among the monomer energies, the LM terms and $\ELEX$.
In a partition of the same determinant into mutually orthogonal monomer blocks,
$\MDD=\mathbf{I}$ and the LM terms vanish, their content being transferred to the
other components. This is why $\Elm$ can change sign between DM- and SQ-SART and
between convergence schemes (Section~\ref{sec:results}), while the total energy
does not change.

The LM terms are nevertheless indispensable: Eq.~\eqref{eq:energy_split} is an
identity, and through their derivatives they enter the embedding potential,
without which the SART iterations can diverge because antisymmetry is lost in
the formalism\cite{dihingia2026symmetry}. Their role recalls, by analogy rather
than equivalence, that of Pulay forces\cite{pulay1969ab}: their value depends on
the representation, here the frame of the occupied space, and they are required
for the correct composition of the energy; unlike Pulay forces, they do not
vanish in the complete-basis-set limit.
\subsection{The SART Embedding Potential}
\label{sec:potential}

\label{sec:variational_strategy}
This section reviews the derivation of all the equations needed to construct the SART[HF] embedding potential. 
To do so the monomer orbitals are optimized by making the energy of Eq.~\eqref{eq:energy_trace} stationary with respect to the molecular orbitals' coefficients, subject only to the orthonormality of the orbitals within each monomer constraints. With the Lagrange multipliers $\lambda_{aa'}$ and $\lambda_{bb'}$ collected in the symmetric matrices $\boldsymbol{\Lambda}_A$ and $\boldsymbol{\Lambda}_B$, the Lagrangian is
\begin{equation}
    \Lagr = \tr\brac{\MPsart\MHX{AB}[\MPsart]} + W_{\rm tot}
    - \tr\brac{\boldsymbol{\Lambda}_A\paren{\mathbf{A}^T\SAO\mathbf{A}-\mathbf{I}}}
    - \tr\brac{\boldsymbol{\Lambda}_B\paren{\mathbf{B}^T\SAO\mathbf{B}-\mathbf{I}}} ,
    \label{eq:lagrangian}
\end{equation}
and no orthogonality is imposed between orbitals of different monomers. We derive the equations for A only as those for B follow by exchanging the labels.

The bra coefficients $\mathbf{A}^T$ and the ket coefficients $\mathbf{A}$ are treated as independent variables, and only the bras are varied. Since the orbitals are real and $\EAB$ does not change when bras and kets are exchanged ($\MPsart\to\MPsart^T$), so the variation of the kets gives the same condition. 
The bra's coefficients enter $\MPsart=\mathbf{C}\MDD\mathbf{C}^T$, with $\mathbf{C}=[\mathbf{A}\,|\,\mathbf{B}]$, in two places: explicitly, in the rows of $\mathbf{C}^T$ that belong to A, and implicitly, in $\MDD=(\SMO)^{-1}$, through the inter-monomer block $(\SMO)_{AB}=\mathbf{A}^T\SAO\mathbf{B}$. This means that to compute the derivative of the Lagrangian with respect to the molecular orbitals' coefficients we need to compute the derivative of the lagrangian with respect to the density matrix and multiply it times the derivative of the density matrix with respect to the coefficients. 
\paragraph{Variation of the energy.}
The two-electron matrix $\MG$ of Eq.~\eqref{eq:G_op} is linear in its argument, and $\tr\brac{\mathbf{M}\,\MG[\mathbf{N}]}=\tr\brac{\mathbf{N}\,\MG[\mathbf{M}]}$ for any two matrices because of the permutational symmetry of the two-electron integrals. Similarly to the Hartree--Fock method, the variation of Eq.~\eqref{eq:energy_trace} is
\begin{equation}
    \delta\EAB
    = \tr\brac{\delta\MPsart\,\MHX{AB}[\MPsart]} + \tfrac{1}{2}\tr\brac{\MPsart\,\MG[\delta\MPsart]}
    = \tr\brac{\MFAB\,\delta\MPsart} ,
    \label{eq:stationarity_chain_rule}
\end{equation}
where
\begin{equation}
    \MFAB = \pdv{\EAB}{\MPsart}
    = \MUA + \MUB + \mathbf{T} + \MG[\MPsart]
    \label{eq:fock_ab}
\end{equation}
is the Fock matrix of the complex \emph{built with the biorthogonal density matrix}, and like in standard HF thepry, the factor $\tfrac{1}{2}$ of Eq.~\eqref{eq:energy_trace} disappears because the two-electron term is quadratic in $\MPsart$. It remains to find $\delta\MPsart$.

\paragraph{Variation of the density matrix.}
\label{sec:variation_P}
Varying the bras of A changes $\mathbf{C}^T$ and the inter-monomer block of the metric:
\begin{equation}
    \delta\mathbf{C}^T=\begin{pmatrix}\delta\mathbf{A}^T\\ \mathbf{0}\end{pmatrix},
    \qquad
    \delta\SMO=\begin{pmatrix}\mathbf{0} & \delta\mathbf{A}^T\SAO\mathbf{B}\\ \mathbf{0} & \mathbf{0}\end{pmatrix},
    \qquad
    \delta\MDD=-\MDD\,\delta\SMO\,\MDD .
    \label{eq:dC_dS}
\end{equation}
where $\SAO$ is the overlap matrix in Atomic Orbitals. In $\mathbf{C}\MDD\,\delta\mathbf{C}^T$ only the A columns of $\mathbf{C}\MDD$ survive, and in $\mathbf{C}\MDD\,\delta\SMO\,\MDD\mathbf{C}^T$ only the A columns of $\mathbf{C}\MDD$ on the left and the B rows of $\MDD\mathbf{C}^T$ on the right are conserved. These are the AO coefficients of the dual orbitals, $\ket{\tilde{a}}=\sum_r\ket{r}D_{ra}$ and $\ket{\tilde{b}}=\sum_r\ket{r}D_{rb}$ (Appendix ~\ref{app:dual_space}, Eq.~\eqref{app:eq:dual_ket}),
\begin{equation}
    \tilde{\mathbf{A}} = \mathbf{A}\MDD^{AA}+\mathbf{B}\MDD^{BA},
    \qquad
    \tilde{\mathbf{B}} = \mathbf{A}\MDD^{AB}+\mathbf{B}\MDD^{BB},
    \label{eq:dual_coeff}
\end{equation}
in terms of which $\MPsartA=\tilde{\mathbf{A}}\mathbf{A}^T$ and $\MPsartB=\tilde{\mathbf{B}}\mathbf{B}^T$ (Eq.~\eqref{eq:P_mono}). Finally we can regroup the terms to obtain $\delta \MPsart$

\begin{equation}
    \delta\MPsart
    = \underbrace{\mathbf{C}\MDD\,\delta\mathbf{C}^T}_{\text{explicit}}
    + \underbrace{\mathbf{C}\,\delta\MDD\,\mathbf{C}^T}_{\text{through }\MDD}
    = \tilde{\mathbf{A}}\,\delta\mathbf{A}^T
    - \tilde{\mathbf{A}}\,\delta\mathbf{A}^T\SAO\mathbf{B}\tilde{\mathbf{B}}^T
    = \tilde{\mathbf{A}}\,\delta\mathbf{A}^T\paren{\mathbf{I}-\SAO\MPsart^{\mathrm{B}^T}} ,
    \label{eq:dP}
\end{equation}
where we used $\mathbf{B}\tilde{\mathbf{B}}^T=\MPsart^{\mathrm{B}^T}$.

\paragraph{Gradient.}
Inserting Eq.~\eqref{eq:dP} in Eq.~\eqref{eq:stationarity_chain_rule} and using the cyclic invariance of the trace, $\delta\EAB=\tr\brac{\delta\mathbf{A}^T\paren{\mathbf{I}-\SAO\MPsart^{\mathrm{B}^T}}\MFAB\tilde{\mathbf{A}}}$, so that
\begin{equation}
    \pdv{\EAB}{A^T_{i\lambda}}
    = \brac{\paren{\mathbf{I}-\SAO\MPsart^{\mathrm{B}^T}}\MFAB\,\tilde{\mathbf{A}}}_{\lambda i} .
    \label{eq:dE_dA}
\end{equation}
Up to the factor 2 from the kets.
\paragraph{From the dual's coefficients to the primary coefficients.}
Eq.~\eqref{eq:dE_dA} is not yet an equation for the coefficients of A: the orbital being varied, $\ket{a_i}$, enters only through the column $i$ of $\MDD$, inside $\tilde{\mathbf{A}}$, and a condition in which the unknown orbitals sit inside the inverse of the metric cannot be solved as a matrix eigenvalue problem for $\mathbf{A}$. The orbitals are brought out of $\MDD$ using the identities 
\begin{equation}
    \MDD^{AA}=\mathbf{I}-\MDD^{AB}\mathbf{B}^T\SAO\mathbf{A},
    \qquad
    \MDD^{BA}=-\MDD^{BB}\mathbf{B}^T\SAO\mathbf{A},
    \label{eq:metric_identity}
\end{equation}
which come from the $(l,a)$ elements of $\MDD\SMO=\mathbf{I}$ with $\MSaa=\mathbf{I}$,
$D_{la}=\delta_{la}-\sum_{b}D_{lb}\braket{b}{a}$ (Eq. (S13) of the Supporting
Information). Inserted in Eq.~\eqref{eq:dual_coeff},
\begin{equation}
    \tilde{\mathbf{A}}
    = \mathbf{A} - \paren{\mathbf{A}\MDD^{AB}+\mathbf{B}\MDD^{BB}}\mathbf{B}^T\SAO\mathbf{A}
    = \paren{\mathbf{I}-\MPsartB\SAO}\mathbf{A} ,
    \label{eq:dual_decoupled}
\end{equation}
so that the duals are obtained by applying the matrix $\mathbf{I}-\MPsartB\SAO$ to $\mathbf{A}$. The gradient becomes
\begin{align}
    \pdv{\EAB}{A^T_{i\lambda}}
    &= \brac{\paren{\mathbf{I}-\SAO\MPsart^{\mathrm{B}^T}}\MFAB\paren{\mathbf{I}-\MPsartB\SAO}\mathbf{A}}_{\lambda i}
    \label{eq:dE_dA_orbitals}\\
    &= \brac{\MFAB\mathbf{A}
       - \MFAB\MPsartB\SAO\mathbf{A}
       - \SAO\MPsart^{\mathrm{B}^T}\MFAB\mathbf{A}
       + \SAO\MPsart^{\mathrm{B}^T}\MFAB\MPsartB\SAO\mathbf{A}}_{\lambda i} ,
    \label{eq:chain_blocks}
\end{align}
in which the coefficients of A appear only on the right, acted upon by a matrix that depends on the orbitals through $\MPsart$ and $\MPsartB$. In the expanded form, Eq.~\eqref{eq:chain_blocks}, $\MPsartB=\MPab+\MPbb$ multiplies $\MFAB$ on the right and its transpose, $\MPsart^{\mathrm{B}^T}=\MPba+\MPbb$, on the left. In practice, we construct the density matrices by blocks.

\subsubsection{SART final equations and exact embedding potential}
\label{sec:embedding_potential}
Adding the variation of the constraint, $\delta\tr\brac{\boldsymbol{\Lambda}_A\paren{\mathbf{A}^T\SAO\mathbf{A}-\mathbf{I}}}=\tr\brac{\delta\mathbf{A}^T\SAO\mathbf{A}\boldsymbol{\Lambda}_A}$, to Eq.~\eqref{eq:dE_dA_orbitals}, the stationarity condition $\delta\Lagr=0$ reads
\begin{equation}
    \paren{\mathbf{I}-\SAO\MPsart^{\mathrm{B}^T}}\MFAB\paren{\mathbf{I}-\MPsartB\SAO}\mathbf{A}
    = \SAO\mathbf{A}\,\boldsymbol{\Lambda}_A .
    \label{eq:stationarity}
\end{equation}
Multiplying on the left by $\mathbf{A}^T$, and using $\mathbf{A}^T\SAO\mathbf{A}=\mathbf{I}$ and $\mathbf{A}^T(\mathbf{I}-\SAO\MPsart^{\mathrm{B}^T})=\tilde{\mathbf{A}}^T$, gives $\boldsymbol{\Lambda}_A=\tilde{\mathbf{A}}^T\MFAB\tilde{\mathbf{A}}$, a symmetric matrix. A rotation $\mathbf{A}\to\mathbf{A}\mathbf{U}_A$ within the occupied space of A leaves $\MPsart$, $\MPsartA$, $\MPsartB$ and the constraints unchanged, and the rotation that diagonalizes $\boldsymbol{\Lambda}_A$ gives the canonical form, the \textbf{SART matrix eigenvalue problem for monomer A}:
\begin{equation}
    \brac{\mathbf{I}
          - \SAO\MPsart^{\text{B}^T}}\MFAB
    \brac{\mathbf{I}
          - \MPsartB\SAO}
    \mathbf{A}
    =\SAO\,\mathbf{A}\, \boldsymbol{\varepsilon} ,
    \label{eq:SART_matrix_A}
\end{equation}
and symmetrically for monomer B:
\begin{equation}
    \brac{\mathbf{I}
          - \SAO\MPsart^{\text{A}^T}}\MFAB
    \brac{\mathbf{I}
          - \MPsartA\SAO}
    \mathbf{B}
    = \SAO\,\mathbf{B}\,\boldsymbol{\varepsilon} .
    \label{eq:SART_matrix_B}
\end{equation}
The matrix on the left is symmetric, because its left factor is the transpose of the right one, $\mathbf{I}-\SAO\MPsart^{\mathrm{B}^T}=(\mathbf{I}-\MPsartB\SAO)^T$, and $\boldsymbol{\varepsilon}$ are the \SART{HF} orbital energies; Eqs.~\eqref{eq:SART_matrix_A}--\eqref{eq:SART_matrix_B} are the form solved in practice. In abstract operator form,
\begin{equation}
    \brac{\hat{I}
          - \hat{\Gamma}^{\mathrm{B}^\dagger}}\hFAB
    \brac{\hat{I}
          - \hGammaB}
    \ket{a}
    = \hQLB \hFAB \hQRB\ket{a} = \sum_{a'}\lambda_{aa'}\ket{a'} ,
    \label{eq:SART_operator_A}
\end{equation}
\begin{equation}
    \brac{\hat{I}
          - \hat{\Gamma}^{\mathrm{A}^\dagger} }\hFAB
    \brac{\hat{I}
          - \hGammaA}
    \ket{b}
    = \hQLA \hFAB \hQRA\ket{b} = \sum_{b'}\lambda_{bb'}\ket{b'} ,
    \label{eq:SART_operator_B}
\end{equation}
where the $\Bar{X}$ notation in $\hQRX{X}$ and $\hQLX{X}$ indicates "not-X". Projecting Eq \ref{eq:SART_operator_A} onto the AO basis functions $\bra{\chi_\mu}$ gives back Eq.~\eqref{eq:stationarity} (Section (S3.6) of the Supporting Information).

To understand equations ~\ref{eq:SART_operator_A} and ~\ref{eq:SART_operator_B} it is important to note that the operators $\hQRB = \hat{I} - \hGammaB$ and $\hQLB = \hat{I} - \hat{\Gamma}^{\mathrm{B}\dagger}$ are oblique projectors (Appendix~\ref{app:projectors}): $\hQRB$ projects onto the orthogonal complement of the occupied orbitals of B, along the span of their duals, and its adjoint $\hQLB$ onto the orthogonal complement of the duals, along the span of the orbitals (Appendix ~\ref{app:projectors}).
$\hGammaB=\sum_{b}\sum_{r}\ket{r}D_{rb}\bra{b}$ projects onto the span of the duals of B, $\ket{\tilde{b}}=\sum_r\ket{r}D_{rb}$, along the subspace orthogonal to all the occupied orbitals of B. Every vector splits uniquely into a component in the span of the duals of B and a component orthogonal to all the orbitals of B, and $\hGammaB$ keeps the first i.e. the component parallel to the dual of B (Appendix~\ref{app:projectors}). Accordingly, $\hQRB$ leaves unchanged any vector orthogonal to every $\ket{b}$ and annihilates every $\ket{\tilde{b}}$, but not the B orbitals themselves, $\hQRB\ket{b}=\ket{b}-\ket{\tilde{b}}$. 

Both $\MPab$ and $\MPbb$ enter the projector because the dual of a B orbital has a component along the A orbitals (Eq.~\eqref{eq:dual_coeff}). In the orthogonal limit, $\MDD\to\mathbf{I}$, both projectors reduce to the standard orthogonal projector $\hat{I}-\OP{B}$ onto the complement of the occupied space of B, and the adjoint on the left keeps the equation Hermitian in the non-orthogonal case.

Writing $\hQRB=\hat{I}-\hGamma+\hGammaA$ and using $\hGamma\ket{a}=\ket{a}$ and $\hGammaA\ket{a}=\ket{\tilde{a}}$ (Appendix~\ref{app:projectors}, property~(ii)),
\begin{equation}
    \hQRB\ket{a} = \ket{a}-\ket{a}+\ket{\tilde{a}} = \ket{\tilde{a}} ,
    \label{eq:QR_dual}
\end{equation}
that is, the right projector $\hQRB$ replaces each A orbital by its dual (built from the orbitals of the previous update, it does so for the new orbitals only at self-consistency; Appendix~\ref{app:projectors}), which is orthogonal to every occupied orbital of B: $\braket{b}{\tilde{a}}=\paren{\SMO\MDD}_{ba}=0$, while the A orbitals keep their overlap unchanged with B orbitals. The Pauli principle is thus enforced through the dual orbitals, without orthogonalizing the A orbitals with respect to the B ones and thus removing the mixing of the orbitals of the two monomers. 

The duals are not an artifact of the projected form of the equations: they already appear in the gradient. In a non-orthogonal frame, the coefficient of $\ket{a}$ in the expansion of a vector $\ket{v}$ of the occupied space is $\braket{\tilde{a}}{v}$, not $\braket{a}{v}$, since $\ket{v}=\sum_r\ket{r}\braket{\tilde{r}}{v}$ (Appendix ~\ref{app:covariant}, Eq.~\eqref{app:eq:two_expansions} ). 
When $\ket{a}$ changes by $\ket{\delta a}$, only the part of the change that leaves the occupied space, $(\hat{I}-\hGamma)\ket{\delta a}$, changes $\hGamma$, and it tilts the occupied space: the projection of each vector $\ket{v}$ of the occupied space onto the varied space acquires the component $(\hat{I}-\hGamma)\ket{\delta a}\braket{\tilde{a}}{v}$, orthogonal to the original space (Appendix ~\ref{eq:stationarity}, Eq.~\eqref{app:eq:dGamma}):
\begin{equation}
    \delta\hGamma=(\hat{I}-\hGamma)\ket{\delta a}\bra{\tilde{a}}+\ket{\tilde{a}}\bra{\delta a}(\hat{I}-\hGamma) .
    \label{eq:dGamma_a}
\end{equation}
The first term comes from the ket of the orbital and the second from its bra. Inserted in $\delta\EAB=\tr\brac{\hFAB\,\delta\hGamma}$, the two terms give the same contribution for real orbitals, so that
\begin{equation}
    \delta\EAB=2\braOket{\delta a}{(\hat{I}-\hGamma)\hFAB}{\tilde{a}} .
    \label{eq:dE_dual}
\end{equation}
This is the Hartree--Fock gradient, which for orthonormal orbitals reads $2(\hat{I}-\hGamma)\hFAB\ket{a}$, with the orbital replaced by its dual. The factor 2 counts the bra and the ket of $\ket{a}$. Eq.~\eqref{eq:dE_dA}, which varies only the bra coefficients, is therefore half of Eq.~\eqref{eq:dE_dual}, up to a vector in the occupied space of A, $(\hGammaA)^{\dagger}\hFAB\ket{\tilde{a}}$. This vector appears because the intra-monomer block of $\SMO$ is held fixed there, and the Lagrange multipliers absorb it (Appendix~\ref{app:stationarity}, after Eq.~\eqref{app:eq:SART_X}). The right projector produces the dual from the orbital, $\hQRB\ket{a}=\ket{\tilde{a}}$ (Eq.~\eqref{eq:QR_dual}). In Eq.~\eqref{eq:SART_operator_A} the Fock operator therefore acts on the duals, as the gradient requires, while the unknowns remain the orbitals $\ket{a}$ that the monomer solver propagates. In the AO basis, $(\mathbf{I}-\MPsartB\SAO)\mathbf{A}=\tilde{\mathbf{A}}$ collects the coefficients of the duals (Eq.~\eqref{eq:dual_decoupled}). The left factor then brings the result back to covariant AO components, the same representation as the right-hand side $\SAO\mathbf{A}\boldsymbol{\varepsilon}$ (Appendix~\ref{app:covariant} and Section (S3.6) of the Supporting Information).

Finally, defining the embedding potential acting on monomer A as
\begin{equation}
    \mathbf{V}^{\text{emb}}_A\mathbf{A}
    =\mathbf{Q}_B^L\MFAB
    \mathbf{Q}_B^R
    \mathbf{A}  - \mathbf{F}^A\mathbf{A},
    \label{eq:embedding_potential}
\end{equation}
with $\mathbf{F}^A$ being the standard Fock operator of A isolated, the SART equations become the generalized eigenvalue problem $(\mathbf{F}^A + \mathbf{V}^{\text{emb}}_A)\mathbf{A}=\SAO\mathbf{A}\boldsymbol{\varepsilon}$, which is solved by the monomer SCF solver independently for each monomer. The SART equations thus follow from the monomer Hartree--Fock equations through two changes: the orthogonal monomer density matrix $\MPiso{X}$ in the Fock operator is replaced by the biorthogonal density matrix of the complex, $\MPsart$, and the resulting Fock operator $\MFAB$, of standard Hartree--Fock form, is flanked by the oblique projectors of the partner. It is important to note that given that the projectors enforce the Pauli principle at each iteration, this embedding potential is therefore exact. 

\subsubsection{Relation and key differences to SCF-MI and other block-localized methods} 
\label{sec:scfmi}

The \SART{HF} ansatz can be related by a family of block-localized methods: the locally projected equations of Stoll \etal\cite{stoll1980use}, SCF-MI\cite{gianinetti1996modification,gianinetti1998extension}, its projection-operator formulation\cite{nagata2001basis}, and ALMO\cite{khaliullin2006efficient}. In all of them the fragment orbitals make the gradient of the same energy functional vanish. The SART equations~\eqref{eq:SART_matrix_A}--\eqref{eq:SART_matrix_B} differ from these methods in two respects: the algebraic form of the stationarity condition, and the variational space in which it is solved. In SCF-MI the orbitals of A satisfy\cite{gianinetti1996modification,nagata2001basis}
\begin{equation}
    \paren{\hat{I}-\OP{B}}\hFAB\paren{\hat{I}-\OP{B}}\ket{a}
    = \paren{\hat{I}-\OP{B}}\ket{a}\,\varepsilon_a 
    \label{eq:scfmi_operator}
\end{equation}
with $\OP{B}=\sum_{b}\ket{b}\bra{b}$ as in the original paper notation. In matrix form,
\begin{equation}
    \brac{\mathbf{I}-\SAO\MPisoB}\MFAB\brac{\mathbf{I}-\MPisoB\SAO}\mathbf{A}
    = \brac{\SAO-\SAO\MPisoB\SAO}\mathbf{A}\,\boldsymbol{\varepsilon},
    \label{eq:scfmi_matrix}
\end{equation}
with $\hFAB$ the same Fock operator of the complex. The projector is now the \emph{orthogonal} projector onto the occupied space of B, associated with $\MPisoB$, it is Hermitian and also projects the metric, so that it is the components of the eigenvectors orthogonal to B that are orthonormal. SART uses instead the \emph{oblique} projector $\hQRB$, with its adjoint on the left and the unprojected metric on the right, so that the monomer orbitals remain orthonormal within each monomer. This is the structure of the locally projected equations of Stoll \etal\cite{stoll1980use}, also used in ALMO\cite{khaliullin2006efficient}: their projector is $\hat{I}-\hat{\rho}+\hat{\rho}_A$, with $\hat{\rho}=\hGamma$ the density operator of the complex and $\hat{\rho}_A=\hGammaA$ its A component, and $\hat{I}-\hat{\rho}+\hat{\rho}_A=\hat{I}-\hGammaB=\hQRB$.

Both forms express the same stationarity condition. Applying $\hat{I}-\hGamma$, the projector onto the virtual space of the complex, to Eq.~\eqref{eq:scfmi_operator} or to Eq.~\eqref{eq:SART_operator_A} removes the right-hand side and the B part of the left projector, and leaves
\begin{equation}
    \paren{\hat{I}-\hGamma}\hFAB\ket{\tilde{a}} = 0 \qquad \forall\, a\in A,
    \label{eq:brillouin_dual}
\end{equation}
because $\hQRB\ket{a}=\ket{\tilde{a}}$ and the vectors $\paren{\hat{I}-\OP{B}}\ket{a}$ span the same space as the duals $\ket{\tilde{a}}$. Equation~\eqref{eq:brillouin_dual} is the occupied--virtual (Brillouin) condition of the complex for variations of the orbitals of A: the two forms have the same solutions and differ only in the orbital energies and in the normalization of the orbitals. They differ, however, in the dimer basis. In the SCF-MI form both sides of Eq.~\eqref{eq:scfmi_matrix} vanish for every occupied orbital of B, whatever the value of $\varepsilon$, since $\paren{\mathbf{I}-\MPisoB\SAO}\mathbf{B}=0$ and
$\paren{\SAO-\SAO\MPisoB\SAO}\mathbf{B}=0$: the two matrices share an $N_B$-dimensional null space, the equation does not determine the B components of the A orbitals, and the generalized eigenvalue problem is singular. SCF-MI avoids this by expanding the A orbitals in the basis functions of A only, where the
projected metric is positive definite. In the SART form the right-hand side is the full AO overlap, which is positive definite, so every relaxation step is a regular generalized eigenvalue problem in the dimer basis. The left-hand side still annihilates the duals of B, which appear as $N_B$ eigenvectors with zero eigenvalue.

The second difference is the variational space. In SCF-MI, ALMO and the BLW method\cite{mo1998theoretical}, $\mat{C}$ is block-diagonal. This removes the BSSE and excludes charge transfer, in the sense that the occupied orbitals of one fragment cannot mix with the virtual orbitals of the other.
The exclusion is only approximate, because the basis functions of one fragment extend over the other, and the separation between polarization and charge transfer depends on the basis set\cite{lao2016energy}. Charge transfer is recovered afterwards, perturbatively or by an unconstrained diagonalization\cite{khaliullin2006efficient}. In SART both coefficient blocks span the dimer basis and Eq.~\eqref{eq:brillouin_dual} holds in full for both monomers. 
Since $\hGamma=\sum_{s}\ket{\tilde{s}}\bra{s}$, the two conditions together are the Hartree--Fock stationarity condition of the complex, $\paren{\hat{I}-\hGamma}\hFAB\hGamma=0$. The same conclusion follows from the wavefunction: $\PsiAB$ is a single Slater determinant, fixed by the subspace spanned by its $\Nocc$ orbitals, and any $\Nocc$-dimensional subspace of the dimer basis can be spanned by $N_A$ and $N_B$ vectors orthonormalized within each group. The \SART{HF} constraints therefore restrict the description of the occupied subspace but not its choice: the variational manifold is the Hartree--Fock one, and the converged energy is the supermolecular Hartree--Fock energy, as confirmed numerically to within $10^{-3}$\kJmol (Section~\ref{sec:results}).

Retaining the full dimer basis has a counterpart. Because the energy depends only on the occupied subspace, its partition into an $N_A$- and an $N_B$-dimensional block is not fixed by the variational principle: adding to the A orbitals any combination of the occupied B orbitals, and re-orthonormalizing within A, leaves $\PsiAB$ and $\EAB$ unchanged, and the same holds with A and B exchanged. The stationary points of Eqs.~\eqref{eq:SART_matrix_A}--\eqref{eq:SART_matrix_B} thus form a family of partitions that share the total energy but differ in $\MPsartA$ and $\MPsartB$, and therefore in the energy components (Section~\ref{sec:eda}). In geometric terms the partition is a gauge freedom: the SART equations fix the point $\hGamma$ of the Grassmann manifold, at convergence the Hartree--Fock occupied space, but not the frame that represents it, and these frames form a family of dimension $2N_AN_B$ (Appendix~\ref{app:stationarity}). Quantities that depend only on $\hGamma$, such as the interaction energy and $\IND$, are gauge-invariant; the components are not. In SCF-MI this freedom is absent, because for linearly independent fragment basis sets a block-diagonal $\mat{C}$ fixes the partition. This is the formal origin of the non-uniqueness of the SART components analysed in Section~\ref{sec:discussion}.

The explicit polarization (X-Pol) methods\cite{gao1997toward,gao1998molecular,xie2007design} relax a product of fragment wavefunctions in the mutual Coulomb field and model inter-fragment exchange by empirical Lennard-Jones terms; antisymmetrizing the product, as in X-Pol-X\cite{cembran2010interfragment}, which is equivalent to BLW, introduces exchange but yields a block-localized wavefunction, so that charge delocalization must be reintroduced through a multistate expansion over delocalized valence-bond states (GX-Pol)\cite{gao2010generalized}. SART shares the antisymmetrized-product structure of X-Pol-X but works in the full dimer basis, so that exchange is treated without approximation and the orbitals of each monomer can acquire components along the virtual orbitals of the partner. Finally, whereas block-localized EDA schemes obtain the charge-transfer energy as the difference between the constrained and unconstrained solutions, SART builds the interaction energy from electrostatic, exchange and induction components defined by the energy functional itself (Section~\ref{sec:eda}).

\subsubsection{Beyond two monomers: Future directions for Many Body SART[HF]}
\label{sec:nmonomers}
Nothing in the derivation depends on the complex being a dimer. For $N$ monomers $\mathrm{X}=\mathrm{A},\mathrm{B},\mathrm{C},\dots$, with orthonormality within each monomer only, $\SMO$ and $\MDD$ become $N\times N$ block matrices, and the 1-RDM and its AO representation decompose into $N$ biorthogonal monomer components,
\begin{equation}
    \hGamma=\sum_{\mathrm{X}}\hGammaX{X},\qquad
    \hGammaX{X}=\sum_{x\in \mathrm{X}}\ket{\tilde{x}}\bra{x},\qquad
    \MPsart=\sum_{\mathrm{X}}\MP{X},\qquad
    \MP{X}=\sum_{\mathrm{Y}}\mathbf{Y}\MDD^{\mathrm{YX}}\mathbf{X}^{T},
    \label{eq:P_mono_N}
\end{equation}
which reduce to Eq.~\eqref{eq:P_mono} for $N=2$. The energy keeps the form of Eq.~\eqref{eq:energy_trace}, with the nuclear attraction of all the monomers and the sum of the inter-monomer nuclear repulsions. Its stationarity with respect to the orbitals of monomer X (Appendix~\ref{app:stationarity}) gives
\begin{equation}
    \brac{\mathbf{I}-\SAO\paren{\MPsart-\MP{X}}^{T}}\MFAB\brac{\mathbf{I}-\paren{\MPsart-\MP{X}}\SAO}\mathbf{X}
    =\SAO\,\mathbf{X}\,\boldsymbol{\varepsilon}_{\mathrm{X}} ,
    \label{eq:SART_matrix_X}
\end{equation}
with $\MFAB$ the Fock matrix of the whole complex, or, in operator form,
\begin{equation}
    \paren{\hat{I}-\hGamma+(\hGammaX{X})^{\dagger}}\hFAB\paren{\hat{I}-\hGamma+\hGammaX{X}}\ket{x}=\sum_{x'\in \mathrm{X}}\ket{x'}\lambda_{x'x} ;
    \label{eq:SART_operator_X}
\end{equation}
for $N=2$, $\MPsart-\MP{A}=\MPsartB$ and Eq.~\eqref{eq:SART_matrix_X} is Eq.~\eqref{eq:SART_matrix_A}. Each monomer is relaxed in the embedding potential of all the others, which enter through the Fock operator of the complex and through the projector $\hat{I}-\hGamma+\hGammaX{X}$, that is, through $\hGamma$ and through $\MDD$, which couples all the monomers. The argument of Section~\ref{sec:scfmi} applies unchanged: in the full basis of the cluster the converged energy is the supermolecular Hartree--Fock energy of the cluster, including its non-additive induction and exchange contributions. The energy separates as in Eq.~\eqref{eq:energy_split}, with one LM term per monomer and an electrostatic--exchange energy that is a sum of pair terms, $\sum_{\mathrm{X}<\mathrm{Y}}\brac{\tr\paren{\MP{X}\mathbf{V}^{\mathrm{Y}}[\MP{Y}]}+\tr\paren{\MP{Y}\mathbf{V}^{\mathrm{X}}[\MP{X}]}}$ plus the nuclear repulsions; since every $\MP{X}$ depends on all the monomers through $\MDD$, each pair term contains many-body contributions. Numerical tests on clusters are left to future work as they will require heavy code refactoring.

\subsection{Iterative Solution and Energy Components}
\label{sec:iterative_eda}

Equations~\eqref{eq:SART_matrix_A}--\eqref{eq:SART_matrix_B} are coupled and non-linear, since $\MFAB$ depends on $\MPsart$. As in Paper~I\cite{dihingia2026symmetry}, they are solved by a cycle of \emph{update} and \emph{relaxation} steps: starting from the isolated monomers, each update builds $\MDD$, $\MPsart$, $\MFAB$ and the embedding potentials of Eq.~\eqref{eq:embedding_potential} from the current orbitals, and each relaxation solves the monomer equations in that fixed embedding, until the change in the interaction energy between updates falls below a threshold.
\label{sec:algorithm}

\subsubsection{Computational schemes: SC and Diagonal approaches}
\label{sec:schemes}

The two schemes used here differ in the relaxation step. In the \emph{self-consistent} (SC) scheme the monomer SCF is converged within the current embedding at every update; if it does not converge within a maximum number of iterations, the last orbitals are passed to the next update. In the \emph{Diagonal} scheme a single diagonalization is performed per update. The SC scheme usually needs fewer updates, while the Diagonal scheme is more stable when the orbitals change substantially, at short range and with strong charge delocalization (Section~\ref{sec:results}).

\subsubsection{Energy components}
\label{sec:eda}

We use the energy components convention of the initial second quantization SART Paper\cite{dihingia2026symmetry}. The \emph{primary} components follow from the energy functional,
\begin{equation}
    \Eint{SART} = \DeltaEA + \DeltaEB + \Elm + \ELST + \EXCH ,
    \label{eq:E_int_primary}
\end{equation}
where $\DeltaE{X}=\braOket{\PhiX{X}}{\HX{X}}{\PhiX{X}}-\EX{X}$ is the apparent deformation energy of monomer X, i.e.\ the change of its Hartree--Fock energy, evaluated with the relaxed orbitals and $\MPiso{X}$, with respect to the isolated monomer; $\Elm=\E{LM}{A}+\E{LM}{B}$; and $\ELST$ and $\EXCH$ are the electrostatic and exchange parts of $\ELEX$. The electrostatic energy is the expectation value of $\VV$ over the Hartree product of the relaxed monomer determinants,
\begin{equation}
    \ELST = \braOket{\PhiA\PhiB}{\VV}{\PhiA\PhiB}
    = \WAB + \sum_{a}\braOket{a}{\hUB}{a} + \sum_{b}\braOket{b}{\hUA}{b} + \sum_{a,b}\mulliken{aa}{bb},
    \label{eq:E_elst}
\end{equation}
and, since the DM formulation evaluates $\ELEX$ as a single quantity, $\EXCH=\ELEX-\ELST$. The \emph{physical} components separate the first-order energies from the effects of relaxation. At the zeroth update the orbitals are those of the isolated monomers and $\ELSTnorel=\elst{10}$, $\EXCHnorel=\exch{10}$. With the relaxation energy $\Erel = \ELSTrel + \EXCHrel$, where $\ELSTrel = \ELST - \ELSTnorel$ and $\EXCHrel = \EXCH - \EXCHnorel$, and the deformation energy $\EdefX{X} = \DeltaE{X} + \E{LM}{X}$ of monomer X, i.e.\ the expectation value of $\HX{X}$ over the antisymmetrized product minus $\EX{X}$ ($\DeltaE{X}$ lacks the intermolecular antisymmetrizer, hence the name \emph{apparent}), the induction and interaction energies are
\begin{equation}
    \IND = \Edef + \Erel ,
    \qquad
    \Eint{SART} = \ELSTnorel + \EXCHnorel + \IND ,
    \label{eq:E_int_physical}
\end{equation}
with $\Edef=\EdefA+\EdefB$. This has the structure of the SAPT interaction energy without dispersion, with $\IND$ obtained to infinite order in the interaction operator.

$\IND$ contains both polarization and charge delocalization, which we do not separate here. A separation requires a second, constrained calculation: in ALMO-EDA the charge-transfer energy is the energy lowering obtained when the block-localized constraint is lifted\cite{khaliullin2007unravelling}, and in SAPT it has been defined as the difference between the induction energies in the dimer- and monomer-centred basis sets\cite{stone2009charge}, or with the full and a regularized interaction potential\cite{misquitta_charge_2013}. The SART analogues would be $\IND^{\mathrm{DCBS}}-\IND^{\mathrm{MCBS}}$, since in the MCBS the variational space of SART is that of SCF-MI, and the difference between $\IND$ and the induction energy obtained in a regularized embedding potential. The deformation energies are not a measure of charge delocalization: they are the cost of the whole relaxation of the monomers, polarization included, and they depend on the partition of the occupied space (Section~\ref{sec:scfmi}). When we describe a complex as having strong charge delocalization (Section~\ref{sec:results}), we use the term in the sense of the ALMO-EDA and SAPT analyses cited there.

\section{Results}
\label{sec:results}

We compare the DM- and SQ-SART formulations, assess DM-SART against SAPT(0)-based references, and apply it to strongly bound complexes with strong charge delocalization, a dative complex and the formation of a chemical bond. All calculations use the aug-cc-pVTZ basis set, with the supermolecular Hartree--Fock interaction energy, $\Eint{HF}$, as benchmark, which is appropriate for a theory based on Hartree--Fock. The results are converged to $10^{-7}$~\Eh in the total interaction energy. DM-SART converges stably to $10^{-9}$~\Eh, but tighter thresholds change the interaction energy by less than $10^{-3}$\kJmol, and $10^{-7}$~\Eh is the tightest threshold at which SQ-SART converges robustly across the systems considered, which makes the comparison like-for-like. Unless otherwise stated, the results refer to the Diagonal scheme; the SC scheme is used for the water dimer, for which it converges throughout the PES, while it fails at short range for \Fwater and \ce{Mg\cdots H2O}, where charge delocalization is largest. Computational details and the complete characterization of the SC and Diagonal schemes are given in Sections S8 and S10 of the Supporting Information.

The systems overlap with those of Paper~I\cite{dihingia2026symmetry}, which allows a direct comparison of the two formulations, and are extended to complexes with strong charge delocalization (CD), often referred to as charge transfer\cite{misquitta_charge_2013}. $\IND$ contains both polarization and CD, which are not separated here (Section~\ref{sec:eda}); the CD contributions quoted below are those of ALMO-EDA and SAPT analyses. \waterdimer is the prototypical hydrogen-bonded complex, with a CD contribution of a few \kJpermol, roughly 10\% of the interaction energy\cite{naseem2021assessment,lao2016energy,stone2009charge}. \Fwater combines a strong ion--dipole interaction with a large CD contribution and is a standard stress test for CD\cite{naseem2021assessment}. \ce{HCl\cdots NH3} is a strongly hydrogen-bonded complex close to the threshold of proton transfer: it is neutral and hydrogen-bonded\cite{cazar1998proton}, but an excess electron is sufficient to form the ionic \ce{NH4+Cl^-}\cite{eustis2008electron}. \ce{H3B\cdots NH3} is a Lewis acid--base adduct with a dative bond, formed by donation from the N lone pair into the empty 2p orbital of boron, with a CD stabilization comparable to the total interaction energy at equilibrium\cite{mo2004charge,mitoraj2011bonding}. Finally, \ce{H^-\cdots OH^+} probes the formation of a chemical bond.

\subsection{DM- versus SQ-SART: the water dimer and the fluoride--water complex}
\label{sec:DM_vs_sq_h2o}
\label{sec:DM_vs_sq_f}

\begin{figure}[h!]
    \centering
    \includegraphics[width=\linewidth]{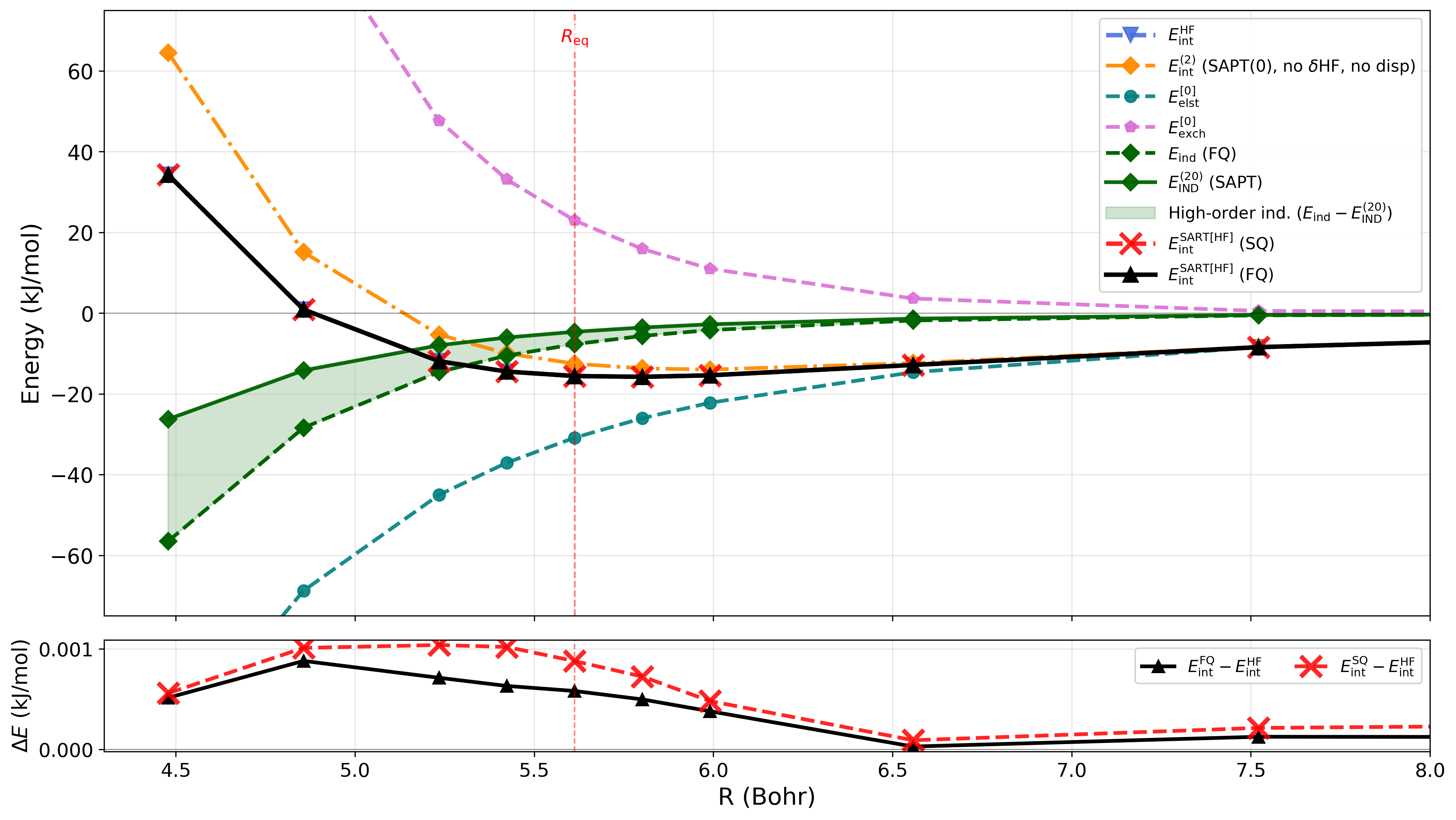}
    \caption{Water dimer (SC scheme): DM-SART (solid black) and SQ-SART (red dotted) interaction energies, $\Eint{HF}$ (azure), $\IND$ (green), $\EIND{20}$ (purple) and $\EintSAPT{2}$ (orange). The shaded region is the induction beyond second order recovered by SART. Bottom panel: deviation of $\Eint{SART[HF]}$ from $\Eint{HF}$ for both formulations.}
    \label{fig:DM_vs_sq_h2o}
\end{figure}

\begin{figure}[h!]
    \centering
    \includegraphics[width=\linewidth]{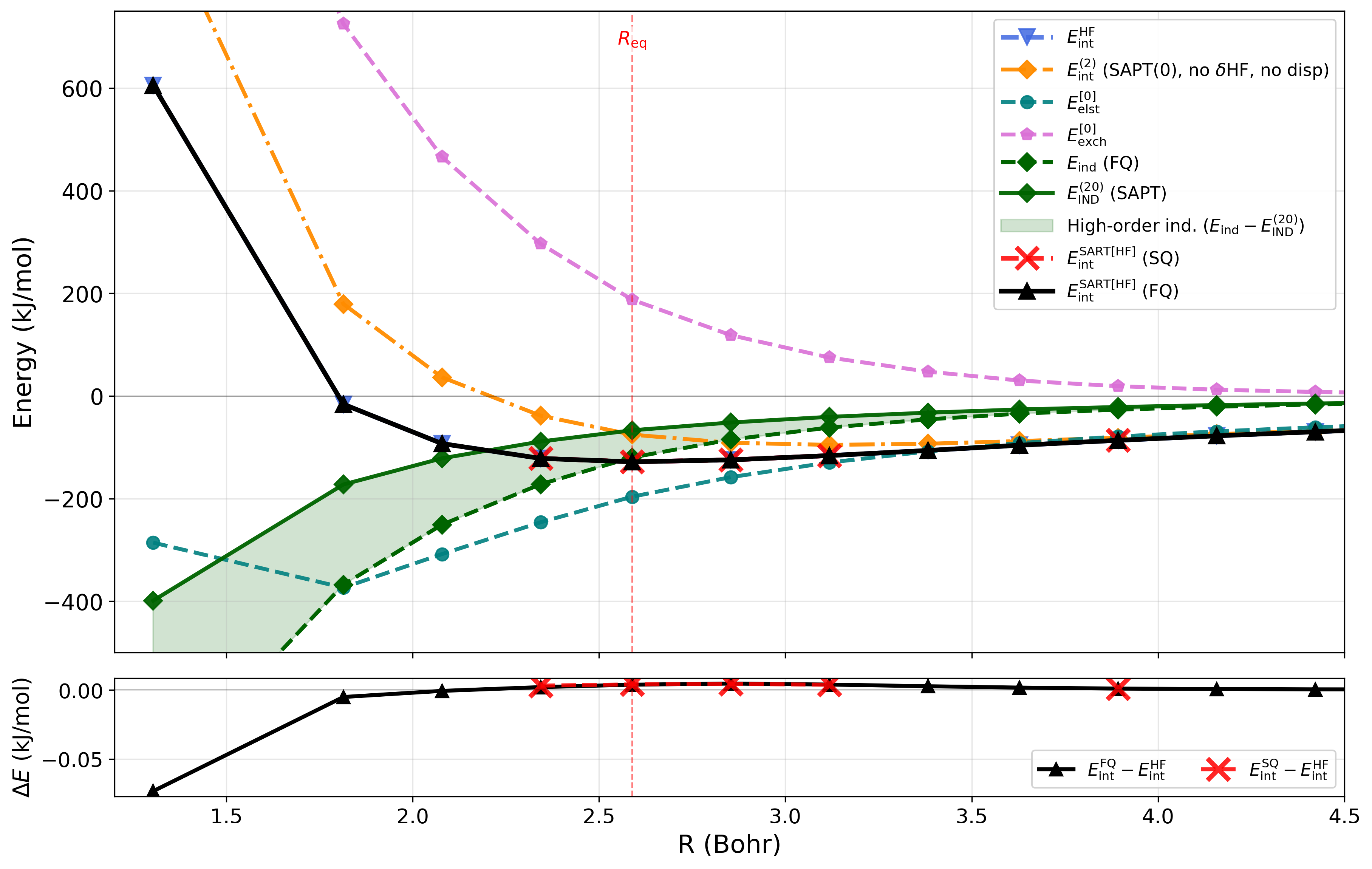}
    \caption{\Fwater (Diagonal scheme); quantities as in Figure~\ref{fig:DM_vs_sq_h2o}. The inset shows the short-range region: DM-SART converges down to $R=1.30$~Bohr, while SQ-SART does not converge at $R=1.30$, $1.81$ and $2.08$~Bohr ($\times$); neither method converges at $R\approx 1.55$~Bohr, which is absent from the scan.}
    \label{fig:DM_vs_sq_f}
\end{figure}

We compare the two formulations on the two systems shared with Paper~I. Figures~\ref{fig:DM_vs_sq_h2o} and \ref{fig:DM_vs_sq_f} report the total interaction energies together with the second-order SAPT(0) induction energy, $\EIND{20}$, and the SAPT(0) interaction energy without $\deltaHF$ and dispersion, $\EintSAPT{2}=\elst{10}+\exch{10}+\EIND{20}$; the shaded region between $\IND$ and $\EIND{20}$ is the induction beyond second order recovered by SART. Three observations follow.

First, the two formulations give the same total interaction energy wherever both converge. For the water dimer the largest difference $|\Eint{DM}-\Eint{SQ}|$ is below $3\times 10^{-4}$\kJmol, and both reproduce $\Eint{HF}$ to within $10^{-3}$\kJmol across the PES (Figure~\ref{fig:DM_vs_sq_h2o}); the same holds for \Fwater wherever SQ-SART converges. The induction beyond second order is substantial: up to $\sim 30$\kJmol for the water dimer at the shortest distance considered ($R=4.48$~Bohr), and larger for \Fwater.

Second, DM-SART converges where SQ-SART does not: for \Fwater, down to $R=1.30$~Bohr, whereas SQ-SART fails below $R=2.34$~Bohr (Figure~\ref{fig:DM_vs_sq_f}). Since both formulations converge to the same energy, the difference lies in the path followed by the iterations rather than in the variational problem; its origin is not yet understood.

\begin{figure}[h!]
    \centering
    \includegraphics[width=\linewidth]{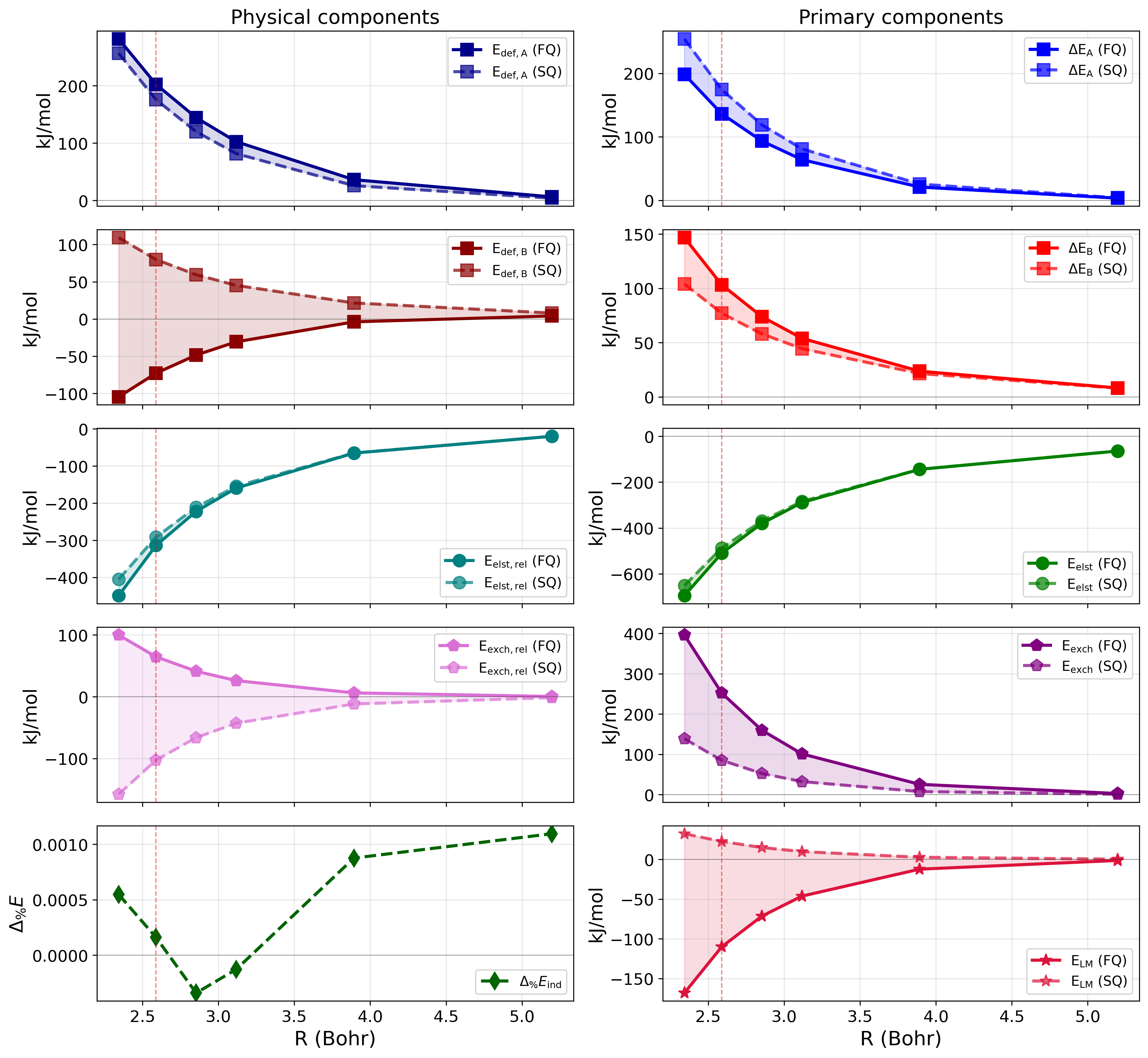}
    \caption{Energy components of \Fwater in DM-SART (solid) and SQ-SART (dotted) (Diagonal scheme); shaded: DM--SQ difference. Left: physical components ($\EdefA$, $\EdefB$, $\ELSTrel$, $\EXCHrel$, $\Delta_{\%} \IND$); right: primary components ($\DeltaEA$, $\DeltaEB$, $\ELST$, $\EXCH$, $\Elm$). The differences reach $\sim 250$\kJmol for $\EXCH$ at the shortest converged point, and $\EdefB$, $\EXCHrel$ and $\Elm$ change sign between the two formulations, while their sum does not change.}
    \label{fig:DM_vs_sq_components_F}
\end{figure}

Third, the total induction energy is the same in the two formulations, but its constituents are not (Figure~\ref{fig:DM_vs_sq_components_F}, and Figure S1 of the Supporting Information for the water dimer). For the water dimer, $\IND$ differs by less than $\sim 0.005\%$ across the PES, while at $R=4.48$~Bohr $\EdefA$ is $-44$\kJmol in DM-SART and $+22$\kJmol in SQ-SART, $\EXCHrel$ is $+27$ and $-63$\kJmol, and $\Elm$ is $-48$ and $+37$\kJmol. For \Fwater at the shortest distance at which SQ-SART converges ($R=2.34$~Bohr), $\IND$ differs by less than $0.003\%$, while $\EXCH$ differs by $247$\kJmol, $\Elm$ by $193$\kJmol and $\EdefB$ by $214$\kJmol, the last two with a change of sign, i.e.\ by more than twice the total interaction energy ($-121.6$\kJmol). Each set of components sums to the same total: the converged occupied space is the same, but its partition into monomer blocks is not fixed by the variational principle (Sections~\ref{sec:scfmi} and \ref{sec:discussion}). In the remainder of this section we use DM-SART only.

\subsection{Strong charge delocalization: \texorpdfstring{\ce{H3B\cdots NH3}}{H3B-NH3} and \texorpdfstring{\ce{HCl\cdots NH3}}{HCl-NH3}}
\label{sec:sart_vs_sapt}

For \ce{H3B\cdots NH3} and \ce{HCl\cdots NH3} we compare $\Eint{SART[HF]}$ with $\Eint{HF}$ and with $\EintSAPT{2}$; their difference $\EintSAPT{2}-\Eint{HF}$ is the induction beyond second order, which SAPT usually accounts for through $\deltaHF$.

\begin{figure}[h!]
    \centering
    \includegraphics[width=\linewidth]{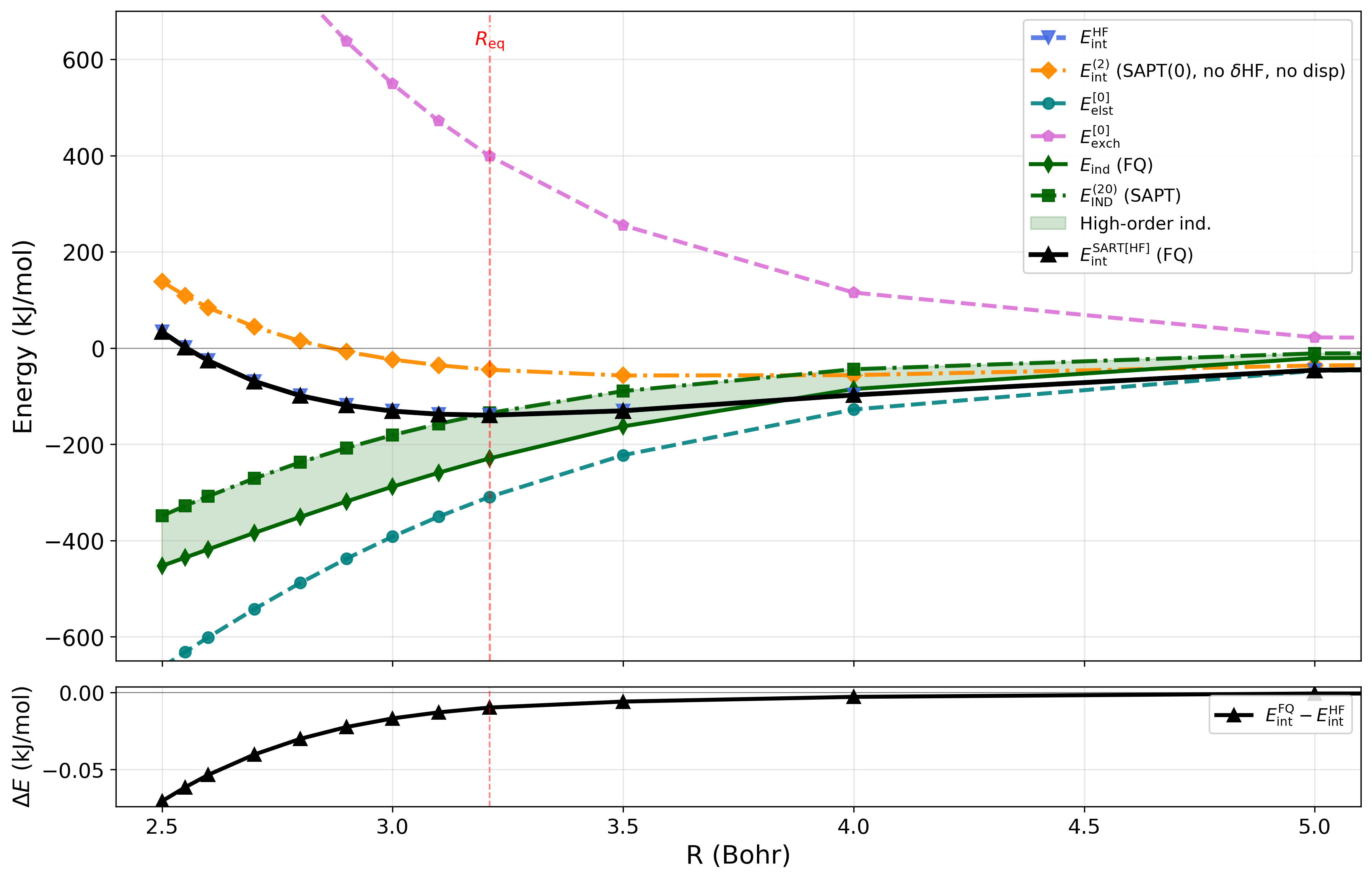}
    \caption{DM-SART vs.\ SAPT(0) for \ce{H3B\cdots NH3} (Diagonal scheme): DM-SART (black), $\Eint{HF}$ (azure) and $\EintSAPT{2}$ (orange); shaded: induction beyond second order recovered by SART. The x-axis is broken between 5.5 and 9.5~Bohr to show the $R=10$~Bohr point. Bottom panel: deviation of DM-SART from $\Eint{HF}$.}
    \label{fig:sart_vs_sapt_h3b_nh3}
\end{figure}

For \ce{H3B\cdots NH3} (Figure~\ref{fig:sart_vs_sapt_h3b_nh3}), DM-SART reproduces $\Eint{HF}$ to within $0.07$\kJmol even at the shortest distance ($R=2.5$~Bohr), whereas $\EintSAPT{2}$ deviates from $\Eint{HF}$ by several tens of \kJpermol already at equilibrium ($R_{\text{eq}}\approx 3.21$~Bohr) and by more than $100$\kJmol at $R=2.5$~Bohr, the induction beyond second order growing rapidly at short range. For \ce{HCl\cdots NH3} (Figure S2 of the Supporting Information) the picture is similar but less pronounced: DM-SART reproduces $\Eint{HF}$ to within $0.013$\kJmol at the shortest distance ($R\approx 2.6$~Bohr), and the induction beyond second order is smaller, consistent with the weaker charge delocalization.

\subsection{SART and chemical bonding}
\label{sec:results_chemical_bonding}

\begin{figure}[h!]
    \centering
    \includegraphics[width=\linewidth]{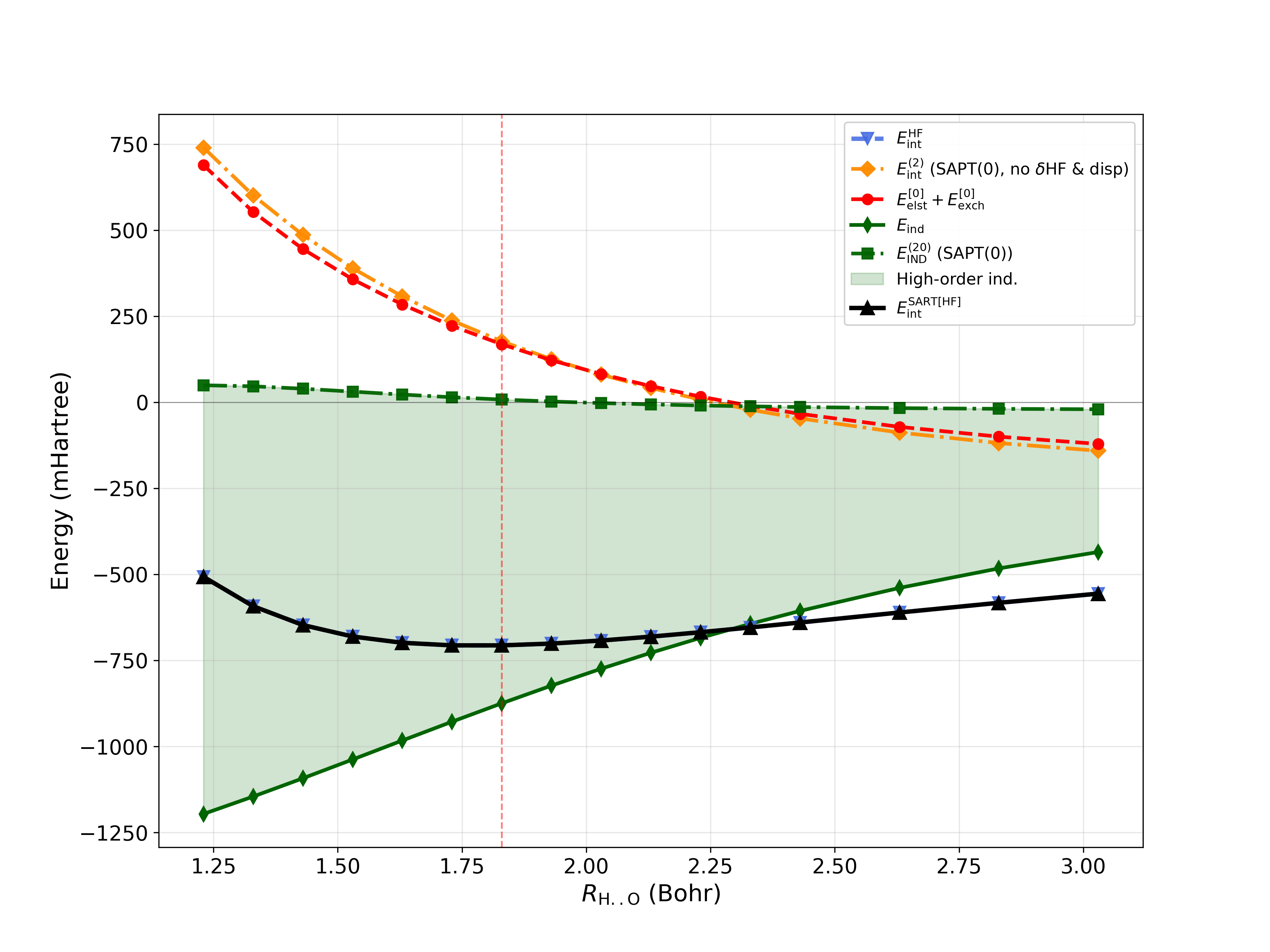}
    \caption{DM-SART vs.\ SAPT(0) for the formation of \ce{H2O} from \ce{H^-\cdots OH^+} (Diagonal scheme). Quantities and colours as in Figure~\ref{fig:sart_vs_sapt_h3b_nh3}, with the sum $\ELSTit{0}+\EXCHit{0}$ instead of the individual components; the $\Eint{HF}$ points are almost entirely hidden by those of \SART{HF}. Energies in \mEh.}
    \label{fig:sart_vs_sapt_h_oh}
\end{figure}

We now apply the formalism to chemical bonding. Since the present implementation is restricted to closed-shell monomers, we use the pathway \ce{H^- + OH^+ -> H2O} (Figure~\ref{fig:sart_vs_sapt_h_oh}), one of the possible routes to the water molecule, as a stress test rather than a realistic reaction. This system cannot be described by perturbation theory: the dispersion-less SAPT(0) interaction energy without $\deltaHF$ is repulsive at the true minimum, and $\EIND{20}$ is almost zero, because exchange-induction almost exactly cancels the polarization contribution. All of the binding comes from induction beyond second order (shaded region), and \SART{HF} agrees with supermolecular Hartree--Fock to within $0.001$~\mEh or less.

\section{Discussion: Non-Uniqueness of the SART Energy Components}
\label{sec:discussion}

Different formulations (present DM and SQ\cite{dihingia2026symmetry}) and different schemes (SC and Diagonal) give the same interaction and induction energies but can give substantially different components: for \Fwater (Figure~\ref{fig:DM_vs_sq_components_F}) the DM and SQ values of $\EXCH$ differ by up to $247$\kJmol and $\Elm$ changes sign, while the interaction energies agree to within $10^{-3}$\kJmol and the induction energies to within $0.003\%$. Two properties of the SART functional account for this. First, the energy depends only on the occupied space of the complex, whereas the components depend on its partition into monomer blocks (Section~\ref{sec:scfmi}): the stationary points of the SART equations form a family of partitions with the same energy, and the formulations and schemes reach different members of it. The two formulations share the occupied--virtual block of the Fock operator, which fixes the stationary points, but define its occupied--occupied and virtual--virtual blocks differently, so that their iterations can follow different paths (Section S7 of the Supporting Information). The partition is a gauge freedom (Appendix~\ref{app:stationarity}), with respect to which the interaction energy and $\IND$ are invariant and the components are not, and the data are consistent with this reading. Second, the interaction energy is stationary with respect to the orbitals, so that its error is quadratic in the error of the orbitals, whereas the components are not stationary and their linear errors cancel only in the sum: in the SART iterations the components converge more slowly than the interaction energy, while $\IND$, which differs from $\Eint{SART}$ only by the first-order energies fixed at the zeroth update, converges at the same rate (Section S10 of the Supporting Information).

Non-unique components are not specific to SART. The assignment of an interaction energy to chemically meaningful contributions involves choices that are not dictated by first principles, as discussed for energy decomposition and composition analyses\cite{phipps2015energy,andrada2020energy,andres2019nine}: the components behave as path functions rather than state functions, and only their sum is an observable, much as adiabatic and diabatic representations describe the same system in different ways, each suited to different purposes\cite{subotnik2008constructing,subotnik2015requisite,mead1982conditions}. Not all members of the family are equally accessible in practice: DM-SART, and the Diagonal scheme in the difficult cases, converge where SQ-SART and the SC scheme fail (Section~\ref{sec:DM_vs_sq_h2o}). The SART components acquire a definite meaning only once the partition is fixed, and a criterion that selects one member of the family, which is beyond the scope of this work, would make them unique.

\section{Conclusions}
\label{sec:conclusions}

We have presented a density-matrix (DM) formulation of \SART{HF} and compared it with the second-quantized (SQ) formulation of Paper~I\cite{dihingia2026symmetry} and with SAPT(0)-based references on \waterdimer, \Fwater, \ce{HCl\cdots NH3}, \ce{H3B\cdots NH3} and on the formation of a chemical bond in \ce{H^-\cdots OH^+}.

The working equations follow from the stationarity of the energy written in terms of the biorthogonal one-particle density matrix of the complex, and take the form of the locally projected equations of Stoll \etal\cite{stoll1980use}: the monomer Fock operator is replaced by the Fock operator of the complex, built with the biorthogonal density matrix and flanked by oblique projectors associated with the partner. SCF-MI, ALMO and BLW share this ansatz but restrict each fragment to its own basis functions, whereas \SART{HF} solves the equations in the full dimer basis, where the variational manifold coincides with the Hartree--Fock one. The embedding is therefore exact at the Hartree--Fock level: \SART{HF} reproduces the supermolecular Hartree--Fock energy while solving only monomer equations, each in the embedding potential of its partner; the Hartree--Fock condition of the complex is satisfied at convergence, but the Fock matrix of the complex is never diagonalized as a whole and the occupied orbitals remain assigned to the monomers. Projection-based embedding is also exact when both subsystems are treated at the same level\cite{manby2012simple}, but it takes the environment from a prior calculation on the whole system and keeps it frozen. Because the orbitals of each monomer can acquire components along the virtual orbitals of the partner, which block-localized methods exclude, the induction energy of \SART{HF} contains, without separating them, polarization and the contribution that these methods assign to charge transfer, to infinite order in the interaction operator. The equations of each monomer involve its partners only through the density matrix of the complex and hold for any number of monomers, giving at convergence the Hartree--Fock energy of the cluster with its non-additive induction and exchange contributions; numerical tests on clusters are left to future work. Only Fock builds with the biorthogonal density matrix and matrix products in the AO basis are needed, so the equations can be implemented with standard SCF technology, without the four-index integral transformation of the present SQ implementation.

Numerically, DM-SART reproduces the supermolecular Hartree--Fock interaction energy along all the potential energy curves studied, to within $0.1$\kJmol. It gives the same total interaction energy as SQ-SART wherever both converge, and converges where SQ-SART does not, most notably at short range in \Fwater, for reasons not yet fully understood. The total induction energies of the two formulations agree, but their components can differ substantially and even change sign: the stationary points share the occupied space of the complex but not its partition into monomer blocks, which the variational principle does not fix. Induction beyond second order, which SAPT usually estimates through $\deltaHF$, exceeds $100$\kJmol at short range in \ce{H3B\cdots NH3}. The formation of a chemical bond, \ce{H^- + OH^+ -> H2O}, is the most stringent test: the second-order induction energy is almost cancelled by exchange-induction, the dispersion-less SAPT(0) interaction energy without $\deltaHF$ is repulsive at the minimum, and all of the binding comes from induction beyond second order, which \SART{HF} recovers to within $10^{-3}$~\mEh with the same equations used for the weakly bound complexes. SAPT truncated at second order cannot describe this regime, and block-localized methods recover charge delocalization only in a separate step\cite{khaliullin2006efficient}.

The DM formulation is the starting point for extending SART to correlated monomers: block-localized references have been used for correlated energy decomposition at the MP2 level\cite{thirman2015energy}, and the same route is open to SART, whose reference is the exact Hartree--Fock determinant of the complex. An extension to Kohn--Sham monomers is less direct, because the biorthogonal monomer density matrices are not $N$-representable on their own. Two open questions remain. A criterion that selects one partition of the occupied space would make the energy components unique (Section~\ref{sec:discussion}); meanwhile, the total induction energy, which does not depend on the partition, can serve as a reference for induction beyond second order against which polarizable embedding models and polarizable force fields are assessed\cite{loco2016qm,loco2021atomistic}. And relaxing the monomers in a regularized embedding potential, in the spirit of regularized SAPT\cite{misquitta_charge_2013}, would separate polarization from charge delocalization (Section~\ref{sec:eda}) independently of the partition of the basis set.

In summary, the proposed density-matrix reformulation of SART[HF] is an embedding method that is exact at the Hartree--Fock level. Its implementation is simpler and more stable then its second quantization counterpart, while being able to describe weakly bound complexes, strongly charge-delocalized complexes, the formation of a chemical bond, and express the interaction through the familiar electrostatic, exchange and induction components.

\appendix
\section{Appendix}
\subsection{Biorthogonal dual basis and the one-particle density matrix}
\label{app:dual_space}

\subsubsection{Dual basis}
\label{app:dual_basis}

Given a set of $N$ linearly independent, not necessarily orthonormal vectors
$\{\ket{\varphi_r}\}_{r=1}^{N}$ in a Hilbert space $\mathcal{H}$ (in our case,
the occupied molecular orbitals, which span only a subspace of the one-electron
space), we define the metric (overlap) matrix
$\SeMO_{rs}=\braket{\varphi_r}{\varphi_s}$. The \emph{dual} (or reciprocal)
basis $\{\bra{\tilde{\varphi}_r}\}_{r=1}^{N}$ is then defined by the
biorthogonality condition
\begin{equation}
    \braket{\tilde{\varphi}_r}{\varphi_s} = \delta_{rs} \qquad \forall\, r,s = 1,\dots,N,
    \label{app:eq:biorth}
\end{equation}
together with the requirement that the dual vectors lie in the span of the
primal set. The second condition is necessary: Eq.~\eqref{app:eq:biorth} alone
determines $\bra{\tilde{\varphi}_r}$ only up to an arbitrary component
orthogonal to $\mathrm{span}\{\ket{\varphi_r}\}$, and it is the restriction to
this span that makes the dual basis unique.

Expanding $\bra{\tilde{\varphi}_r}$ in the primal set,
$\bra{\tilde{\varphi}_r} = \sum_s X_{rs}\bra{\varphi_s}$, and imposing
Eq.~\eqref{app:eq:biorth} gives $\mathbf{X}\SMO=\mathbf{I}$, hence
$\mathbf{X}=\MDD=(\SMO)^{-1}$. The dual basis elements are therefore
\begin{equation}
    \bra{\tilde{\varphi}_r} = \sum_s D_{rs}\bra{\varphi_s}.
    \label{app:eq:dual_basis}
\end{equation}
In an orthonormal basis, $\SMO=\mathbf{I}$, hence $\MDD=\mathbf{I}$ and the
dual basis coincides with the primal one. In a non-orthogonal basis the two are
distinct, and $\MDD$ is the metric of the dual basis, since
$\braket{\tilde{\varphi}_r}{\tilde{\varphi}_s} = D_{rs}$.
Since $\MDD$ is Hermitian, the dual kets are
\begin{equation}
    \ket{\tilde{\varphi}_r}=\sum_s\ket{\varphi_s}D_{sr},
    \qquad
    \braket{\varphi_r}{\tilde{\varphi}_s}=\delta_{rs}.
    \label{app:eq:dual_ket}
\end{equation}

\subsubsection{The one-particle density matrix}
\label{app:gamma_projector}
Written with the primal and dual bases, the orthogonal projector onto the
occupied space is
\begin{equation}
    \hGamma
    = \sum_r \ket{\varphi_r}\bra{\tilde{\varphi}_r}
    = \sum_r \ket{\tilde{\varphi}_r}\bra{\varphi_r}
    = \sum_{rs} \ket{\varphi_r} D_{rs}\bra{\varphi_s},
    \label{app:eq:gamma_identity}
\end{equation}
which is the SART 1-RDM of Eq.~\eqref{eq:gamma_op}. It is Hermitian;  because $\MDD$ is idempotent, as $\MDD\SMO\MDD=\MDD$;  and of trace
$\tr[\MDD\SMO]=\Nocc$ (proofs and the $N$-representability conditions in Section S2.2 of the Supporting Information). Without $\MDD$, the naive sum is not idempotent unless $\SMO=\mathbf{I}$: $\paren{\sum_r\ket{\varphi_r}\bra{\varphi_r}}^2
=\sum_{rs}\ket{\varphi_r}\SeMO_{rs}\bra{\varphi_s}$.

\paragraph{Block structure and connection to the LM terms.}
With the A/B partition, the dual of an orbital of A is
\begin{equation}
    \ket{\tilde{a}} = \sum_{a'}\ket{a'}D_{a'a} + \sum_b\ket{b}D_{ba}
    = \ket{a}-\hGammaB\ket{a},
    \label{app:eq:dual_a}
\end{equation}
where the second form follows from $D_{la}=\delta_{la}-\sum_b D_{lb}\braket{b}{a}$ (Eq.~\eqref{eq:metric_identity}). Both corrections to $\ket{a}$, i.e., the inclusion of B orbitals with amplitudes $D_{ba}$ and the deviation of $\MDD^{AA}$ from the identity, are driven by the inter-monomer overlap and vanish with it. They have two consequences. First, the AO coefficients of the duals are $\tilde{\mathbf{A}}=\mathbf{A}\MDD^{AA}+\mathbf{B}\MDD^{BA}$ (Eq.~\eqref{eq:dual_coeff}), so that $\MPsartA=\tilde{\mathbf{A}}\mathbf{A}^T=\MPaa+\MPba$ contains a cross block. For B the same argument gives $\MPsartB=\MPbb+\MPab$, which is why both $\MPab$ and $\MPbb$ enter the projector $\hQRB$ of Section~\ref{sec:embedding_potential}. Second, the internal energy of A evaluated with $\hGammaA=\sum_a\ket{\tilde{a}}\bra{a}$, rather than with the orthogonal projector $\OP{A}=\sum_a\ket{a}\bra{a}$ of the isolated monomer, differs from the latter by exactly $\E{LM}{A}$ (Eq.~\eqref{eq:LM_origin}).
\subsubsection{Covariant and contravariant components}
\label{app:covariant}
Since $\hGamma$ acts as the identity on the occupied space
(Eq.~\eqref{app:eq:gamma_identity}), a vector $\ket{u}$ of that space can be
expanded in either basis,
\begin{equation}
    \ket{u}=\sum_r\ket{\varphi_r}\braket{\tilde{\varphi}_r}{u}
           =\sum_r\ket{\tilde{\varphi}_r}\braket{\varphi_r}{u}.
    \label{app:eq:two_expansions}
\end{equation}
The coefficients on the orbitals, $\braket{\tilde{\varphi}_r}{u}$, are the
\emph{contravariant} components of $\ket{u}$, and the coefficients on the duals,
$\braket{\varphi_r}{u}$, are its \emph{covariant} components; the two coincide
only in an orthonormal basis. The distinction holds in any non-orthogonal
basis~\cite{Artacho1991,HeadGordon1998}. In a basis $\{\ket{e_\mu}\}$ with
metric $G_{\mu\nu}=\braket{e_\mu}{e_\nu}$, the expansion coefficients $c_\mu$ of
$\ket{u}=\sum_\mu\ket{e_\mu}c_\mu$ are contravariant, and the projections
$\braket{e_\mu}{u}=(\mathbf{G}\mathbf{c})_\mu$ are covariant. An operator
$\hat{O}$ likewise has a contravariant matrix, defined by
$\hat{O}=\sum_{\mu\nu}\ket{e_\mu}O^{\mathrm{contra}}_{\mu\nu}\bra{e_\nu}$, and a
covariant matrix, $O^{\mathrm{cov}}_{\mu\nu}=\braOket{e_\mu}{\hat{O}}{e_\nu}$,
related by $\mathbf{O}^{\mathrm{cov}}=\mathbf{G}\,\mathbf{O}^{\mathrm{contra}}\mathbf{G}$.
In the AO basis, the MO coefficients $\mathbf{C}$ and the density matrix
$\MPsart$ are contravariant, while $\SAO$, the Fock matrix $\MFAB$ and
$\SAO\mathbf{C}$ are covariant. The main text uses two consequences: the trace
of a covariant matrix with a contravariant one needs no metric, as in
$\EAB=\tr[\MPsart\boldsymbol{\mathcal{H}}]$, and an operator acts on
contravariant coefficients through the mixed matrix
$\mathbf{O}^{\mathrm{contra}}\SAO$, as $\hGammaB$ does through $\MPsartB\SAO$ in
Eq.~\eqref{eq:dual_decoupled}. Proofs, the representations of $\hGamma$ in the
AO and MO bases and the covariant form of the SART equations are in
Section S3 of the Supporting Information.

\subsection{Matrix elements over the antisymmetrized product}
\label{app:integrals}
Matrix elements over the antisymmetrized product $\Anti\PhiA\PhiB$ follow from L\"owdin's generalization of the Slater--Condon rules to non-orthogonal orbitals\cite{lowdin1955quantum}. The generalized rules have the same form as the rules for orthonormal orbitals, with one change: each ket orbital is
replaced by its dual, $\ket{a}\to\ket{\tilde{a}}=\sum_r\ket{r}D_{ra}$
(Eq.~\eqref{app:eq:dual_ket}). For instance, the one-electron term
$\sum_a\braOket{a}{\hat{o}}{a}$ becomes
$\sum_a\braOket{a}{\hat{o}}{\tilde{a}}=\sum_a\sum_r\braOket{a}{\hat{o}}{r}D_{ra}$.
As in Section~\ref{sec:rho}, $i\in\A$ denotes the electrons placed in the
orbitals of A in $\PhiA\PhiB$, and similarly for B. With $a,a'$ the occupied
orbitals of A, $b$ those of B, and $p,r,s$ any occupied orbital of the complex,
\begin{align}
    \expvalnormA{\PhiA\PhiB}{\textstyle\sum_{i\in\A}\hat{o}(i)}
    &= \sum_{a}\sum_{r}\braOket{a}{\hat{o}}{r}\,D_{ra},
    \label{app:eq:slater_1e_A}\\
    \expvalnormA{\PhiA\PhiB}{\textstyle\sum_{i}\hat{o}(i)}
    &= \sum_{p}\sum_{r}\braOket{p}{\hat{o}}{r}\,D_{rp},
    \label{app:eq:slater_1e}\\
    \expvalnormA{\PhiA\PhiB}{\textstyle\frac{1}{2}\sum_{i\neq j\in\A}r_{ij}^{-1}}
    &= \frac{1}{2}\sum_{a,a'}\sum_{r,s}\brac{\mulliken{ar}{a's}-\mulliken{as}{a'r}}D_{ra}D_{sa'},
    \label{app:eq:slater_2e_AA}\\
    \expvalnormA{\PhiA\PhiB}{\textstyle\sum_{i\in\A}\sum_{j\in\B}r_{ij}^{-1}}
    &= \sum_{a}\sum_{b}\sum_{r,s}\brac{\mulliken{ar}{bs}-\mulliken{as}{br}}D_{ra}D_{sb}.
    \label{app:eq:slater_2e_AB}
\end{align}
The terms with $a=a'$ in Eq.~\eqref{app:eq:slater_2e_AA} vanish identically, so
the sum can be left unrestricted. For a fully symmetric operator such as $\sum_i\hat{o}(i)$, moving $\Anti$ to the ket leaves the expectation value unchanged (Eq. (S55) of the Supporting Information), the operators in
Eqs.~\eqref{app:eq:slater_1e_A}, \eqref{app:eq:slater_2e_AA} and
\eqref{app:eq:slater_2e_AB} are not symmetric, and for them the matrix element
with $\Anti$ on the ket is taken as the definition, as in SRS perturbation theory.
When the inter-monomer overlap vanishes, each dual reduces to its orbital and the standard Slater--Condon rules are recovered. Setting $\hat{o}(i)=\delta(\rr_i-\rr)$ in
Eq.~\eqref{app:eq:slater_1e} gives the density of
Eq.~\eqref{eq:rho_from_gamma}, applying Eqs.~\eqref{app:eq:slater_1e_A}--\eqref{app:eq:slater_2e_AB} to $\HA$,
$\HB$ and $\VV$ gives the orbital forms of the energy, of $\ELEX$ and of the LM
terms, Eqs.(S41), (S42) and
(S43)--(S44) of the Supporting
Information. The proof, based on Jacobi's formula for the
derivatives of $\det\SMO$, is given in Section S4.3 of
the Supporting Information.

\subsection{Monomer components of $\hGamma$ and the SART projectors}
\label{app:projectors}
This appendix collects the properties of the projectors that appear in the SART equations. The proofs use only the biorthogonality of the dual orbitals and the orthonormality of the orbitals within each monomer, and they hold for any number of monomers. X and Y label monomers, $x,x'\in X$ and $y\in Y$ their occupied orbitals, and $r,s,t,u$ run over all the occupied orbitals of the complex. The orbitals are real, as in the rest of the paper.

\paragraph{Projectors: terminology.}
A linear operator $\hat{\Pi}$ is a projector if $\hat{\Pi}^2=\hat{\Pi}$. Every vector then splits in a unique way as
\begin{equation}
    \ket{v}=\hat{\Pi}\ket{v}+\paren{\hat{I}-\hat{\Pi}}\ket{v},
    \label{app:eq:proj_split}
\end{equation}
where the first term lies in the range $\mathcal{R}(\hat{\Pi})$ and the second in the kernel $\mathcal{K}(\hat{\Pi})$, because $\hat{\Pi}\paren{\hat{I}-\hat{\Pi}}=\hat{\Pi}-\hat{\Pi}^2=0$. One says that $\hat{\Pi}$ projects \emph{onto} $\mathcal{R}(\hat{\Pi})$ \emph{along} $\mathcal{K}(\hat{\Pi})$. The complementary projector $\hat{I}-\hat{\Pi}$ projects onto $\mathcal{K}(\hat{\Pi})$ along $\mathcal{R}(\hat{\Pi})$. A projector is Hermitian (an orthogonal projector) if and only if its kernel is the orthogonal complement of its range, otherwise it is oblique. $\hGamma$ is an orthogonal projector (Appendix~\ref{app:gamma_projector}), but its monomer components are oblique.

\paragraph{Monomer components of $\hGamma$.}
With the dual orbitals of Eq.~\eqref{app:eq:dual_ket}, $\hGamma=\sum_{r}\ket{\tilde{r}}\bra{r}$ (Eq.~\eqref{app:eq:gamma_identity}), and its monomer components are
\begin{equation}
    \hGammaX{X}=\sum_{x\in X}\ket{\tilde{x}}\bra{x}=\sum_{x\in X}\sum_{r}\ket{r}D_{rx}\bra{x},
    \qquad
    \sum_{X}\hGammaX{X}=\hGamma .
    \label{app:eq:gammaX}
\end{equation}
The AO representation of $\hGammaX{X}$ is the biorthogonal monomer pseudo-density matrix of Eq.~\eqref{eq:P_mono}. All the properties below follow from the biorthogonality relation, Eq.~\eqref{app:eq:dual_ket}, and from the orthonormality within each monomer, $\braket{x}{x'}=\delta_{xx'}$.
\begin{enumerate}[label=(\roman*)]
    \item \emph{Idempotency and complementarity.} $\hGammaX{X}\hGammaX{Y}=\sum_{x,y}\ket{\tilde{x}}\braket{x}{\tilde{y}}\bra{y}=\delta_{XY}\,\hGammaX{X}$, by Eq.~\eqref{app:eq:dual_ket}. Each $\hGammaX{X}$ is therefore a projector, and the components of different monomers annihilate each other. Since $\braket{x}{\tilde{x}'}=\delta_{xx'}$, $\tr\hGammaX{X}=N_X$, so each monomer pseudo-density integrates to the electron count of its monomer.
    \item \emph{Action on the orbitals and on their duals.} $\hGammaX{X}\ket{x'}=\sum_{x}\ket{\tilde{x}}\braket{x}{x'}=\ket{\tilde{x}'}$; $\hGammaX{X}\ket{\tilde{x}'}=\ket{\tilde{x}'}$; $\hGammaX{X}\ket{\tilde{y}}=0$ for $Y\neq X$. Furthermore $\hGammaX{X}\ket{v}=0$ for every $\ket{v}$ orthogonal to the occupied space of the complex. In particular, $\hGammaX{X}$ maps the occupied orbitals of X onto their duals.
    \item \emph{Range and kernel.} By (ii), $\mathcal{R}(\hGammaX{X})=\mathrm{span}\{\ket{\tilde{x}}\}$, an $N_X$-dimensional subspace of the occupied space of the complex; and $\mathcal{K}(\hGammaX{X})=\{\ket{v}:\braket{x}{v}=0\ \forall x\in X\}$, the orthogonal complement of the occupied orbitals of X. $\hGammaX{X}$ therefore projects onto the span of the duals of X along the orthogonal complement of the orbitals of X. Explicitly, the split~\eqref{app:eq:proj_split} reads
    \begin{equation}
        \ket{v}=\sum_{x}\ket{\tilde{x}}\braket{x}{v}+\Big(\ket{v}-\sum_{x}\ket{\tilde{x}}\braket{x}{v}\Big),
    \end{equation}
    in which the second term is orthogonal to every $\ket{x'}$, since $\braket{x'}{v}-\sum_{x}\braket{x'}{\tilde{x}}\braket{x}{v}=0$, and $\hGammaX{X}$ keeps the first.
    \item \emph{Hermiticity.} $(\hGammaX{X})^{\dagger}=\sum_{x}\ket{x}\bra{\tilde{x}}$, which equals $\hGammaX{X}$ only if $\ket{\tilde{x}}=\ket{x}$ for every $x$, that is, only if the orbitals of X are orthogonal to those of all the other monomers. In that limit $\MDD^{XX}=\mathbf{I}$, $\hGammaX{X}$ reduces to the orthogonal projector $\OP{X}=\sum_{x}\ket{x}\bra{x}$, and its range is the orthogonal complement of its kernel. Otherwise the duals of X differ from the orbitals of X, and $\hGammaX{X}$ is oblique. 
    Its adjoint, $(\hGammaX{X})^{\dagger}=\sum_{x}\ket{x}\bra{\tilde{x}}$, projects onto $\mathrm{span}\{\ket{x}\}$ along the vectors orthogonal to the duals of X.
\end{enumerate}
On the occupied space, $\hGammaX{X}$ keeps the X terms of the expansion of a vector in the dual basis, $\ket{u}=\sum_r\ket{\tilde{r}}\braket{r}{u}$, and $(\hGammaX{X})^{\dagger}$ the X terms of its expansion in the orbital basis, $\ket{u}=\sum_r\ket{r}\braket{\tilde{r}}{u}$. Table~\ref{app:tab:projectors} collects the resulting actions, together with those of the SART projectors defined below.

\begin{table}[htbp]
\centering
\small
\renewcommand{\arraystretch}{1.55}
\setlength{\tabcolsep}{5pt}
\begin{tabular}{lccccc}
\toprule
 & $\ket{x'}$ & $\ket{\tilde{x}'}$ & $\ket{y}$ & $\ket{\tilde{y}}$ & $\ket{v}$ \\
\midrule
$\hGammaX{X}$                 & $\ket{\tilde{x}'}$ & $\ket{\tilde{x}'}$ & $\sum_{x}\ket{\tilde{x}}S_{xy}$ & $0$ & $0$ \\
$\hQRX{X}$                    & $\ket{\tilde{x}'}$ & $\ket{\tilde{x}'}$ & $\sum_{x}\ket{\tilde{x}}S_{xy}$ & $0$ & $\ket{v}$ \\
$\hGammaX{Y}$                 & $\sum_{y'}\ket{\tilde{y}'}S_{y'x'}$ & $0$ & $\ket{\tilde{y}}$ & $\ket{\tilde{y}}$ & $0$ \\
\midrule
$(\hGammaX{X})^{\dagger}$     & $\ket{x'}$ & $\sum_{x}\ket{x}D_{xx'}$ & $0$ & $\sum_{x}\ket{x}D_{xy}$ & $0$ \\
$\hQLX{X}$                    & $\ket{x'}$ & $\sum_{x}\ket{x}D_{xx'}$ & $0$ & $\sum_{x}\ket{x}D_{xy}$ & $\ket{v}$ \\
$(\hGammaX{Y})^{\dagger}$     & $0$ & $\sum_{y'}\ket{y'}D_{y'x'}$ & $\ket{y}$ & $\sum_{y'}\ket{y'}D_{y'y}$ & $0$ \\
\midrule
$\OP{X}$                      & $\ket{x'}$ & $\ket{x'}$ & $\sum_{x}\ket{x}S_{xy}$ & $0$ & $0$ \\
\bottomrule
\end{tabular}
\caption{Action of the projectors of Appendix~\ref{app:projectors} on an occupied
orbital of monomer X, $\ket{x'}$, and its dual; on an occupied orbital of another
monomer $Y\neq X$, $\ket{y}$, and its dual; and on a vector $\ket{v}$ orthogonal
to the occupied space of the complex. $S_{rs}$ and $D_{rs}$ are the elements of
$\SMO$ and $\MDD$. Every entry follows from Eqs.~\eqref{app:eq:two_expansions}
and~\eqref{app:eq:QR_general}. On the occupied space the SART projectors
$\hQRX{X}$ and $\hQLX{X}$ act as $\hGammaX{X}$ and $(\hGammaX{X})^{\dagger}$, and
they leave $\ket{v}$ unchanged. For a dimer, $\hQRX{X}=\hat{I}-\hGammaX{Y}$ and
$\hQLX{X}=\hat{I}-(\hGammaX{Y})^{\dagger}$, so that in each column the entries
of $\hQRX{X}$ and $\hGammaX{Y}$, and those of $\hQLX{X}$ and
$(\hGammaX{Y})^{\dagger}$, add up to the vector at the head of the column.}
\label{app:tab:projectors}
\end{table}

\paragraph{The SART projectors.}
For monomer X, the right projector of the SART equations in MB-\SART{HF} is the
complement of the components of all the other monomers,
\begin{equation}
    \hQRX{X}=\hat{I}-\sum_{Y\neq X}\hGammaX{Y}=\hat{I}-\hGamma+\hGammaX{X},
    \qquad
    \hQLX{X}=\paren{\hQRX{X}}^{\dagger}=\hat{I}-\hGamma+(\hGammaX{X})^{\dagger},
    \label{app:eq:QR_general}
\end{equation}
where the bar reads ``not X''. For a dimer, $\hQRB=\hat{I}-\hGammaB$ and
$\hQLB=\hat{I}-\hat{\Gamma}^{\mathrm{B}\dagger}$ are the projectors of
Eq.~\eqref{eq:SART_operator_A}, and $\hQRA=\hat{I}-\hGammaA$ and
$\hQLA=\hat{I}-\hat{\Gamma}^{\mathrm{A}\dagger}$ those of
Eq.~\eqref{eq:SART_operator_B}. By (i), $\sum_{Y\neq X}\hGammaX{Y}$ is
idempotent, and so is its complement: $\hQRX{X}$ projects onto the vectors
orthogonal to all the occupied orbitals of the partners of X, along the span of
their duals, and $\hQLX{X}$ onto the vectors orthogonal to the duals of the
partners, along the span of their orbitals. Their action follows from (ii) and
from $\hGamma\ket{r}=\ket{r}$:
\begin{align}
    \hQRX{X}\ket{x}&=\ket{x}-\ket{x}+\ket{\tilde{x}}=\ket{\tilde{x}}, &
    \hQRX{X}\ket{\tilde{x}}&=\ket{\tilde{x}}-\ket{\tilde{x}}+\ket{\tilde{x}}=\ket{\tilde{x}},
    \nonumber\\
    \hQRX{X}\ket{y}&=\hGammaX{X}\ket{y}=\sum_{x}\ket{\tilde{x}}\braket{x}{y}, &
    \hQRX{X}\ket{\tilde{y}}&=\hGammaX{X}\ket{\tilde{y}}=0 ,
    \label{app:eq:QR_action}
\end{align}
for $Y\neq X$, while vectors orthogonal to the occupied space of the complex are
left unchanged. On the occupied space, therefore, $\hQRX{X}$ acts as
$\hGammaX{X}$ and $\hQLX{X}$ as $(\hGammaX{X})^{\dagger}$
(Table~\ref{app:tab:projectors}). For a dimer, the third relation reads
$\hQRB\ket{b}=\hGammaA\ket{b}=\ket{b}-\ket{\tilde{b}}$. The first relation is
Eq.~\eqref{eq:QR_dual} for any number of monomers.

The right projector does not map every vector onto a dual: it gives the duals only when it acts on the occupied orbitals of X from which it is built. The reason is the split of $\ket{x}$ within the occupied space,
\begin{equation}
    \ket{x}=\hGamma\ket{x}=\sum_{s}\ket{\tilde{s}}\braket{s}{x}=\ket{\tilde{x}}+\sum_{Y\neq X}\sum_{y}\ket{\tilde{y}}\braket{y}{x},
    \label{app:eq:x_split}
\end{equation}
in which the first term is orthogonal to all the orbitals of the partners and the second lies in the span of their duals. $\hQRX{X}$ removes the second. During a relaxation step the projector is built from the orbitals of the previous update, so the first relation of Eq.~\eqref{app:eq:QR_action} holds for the new orbitals only at self-consistency.

\subsection{Variation of $\hGamma$, stationarity conditions and gauge freedom}
\label{app:stationarity}
Notation is as in Appendix~\ref{app:projectors}: X and Y label monomers,
$x,x'\in X$ their occupied orbitals, and $r,s,t,u$ all the occupied orbitals
of the complex.\\ 

Under a variation of the occupied orbitals, $\ket{r}\to\ket{r}+\ket{\delta r}$, the metric changes by $\delta\SeMO_{tu}=\braket{\delta t}{u}+\braket{t}{\delta u}$, and its inverse by $\delta\MDD=-\MDD\,\delta\SMO\,\MDD$. Varying $\hGamma=\sum_{rs}\ket{r}D_{rs}\bra{s}$ gives three terms,
\begin{align}
    \delta\hGamma
    &=\sum_{rs}\ket{\delta r}D_{rs}\bra{s}+\sum_{rs}\ket{r}D_{rs}\bra{\delta s}
      -\sum_{rstu}\ket{r}D_{rt}\paren{\braket{\delta t}{u}+\braket{t}{\delta u}}D_{us}\bra{s}
    \nonumber\\
    &=\sum_{r}\ket{\delta r}\bra{\tilde{r}}+\sum_{s}\ket{\tilde{s}}\bra{\delta s}
      -\sum_{t}\ket{\tilde{t}}\bra{\delta t}\hGamma-\hGamma\sum_{u}\ket{\delta u}\bra{\tilde{u}}
    \nonumber\\
    &=\paren{\hat{I}-\hGamma}\sum_{r}\ket{\delta r}\bra{\tilde{r}}+\sum_{r}\ket{\tilde{r}}\bra{\delta r}\paren{\hat{I}-\hGamma},
    \label{app:eq:dGamma}
\end{align}
where we used $\sum_{s}D_{rs}\bra{s}=\bra{\tilde{r}}$, $\sum_{r}\ket{r}D_{rt}=\ket{\tilde{t}}$, $\sum_{u}\ket{u}\bra{\tilde{u}}=\hGamma$ and $\sum_{t}\ket{\tilde{t}}\bra{t}=\hGamma$. Two consequences follow. First, only the component of $\ket{\delta r}$ outside the occupied space of the complex changes $\hGamma$: a variation within the occupied space (a rotation among the orbitals of one monomer, or the admixture of occupied orbitals of the other monomers) leaves $\hGamma$, and therefore $\PsiAB$ and $\EAB$, unchanged. Second, each variation $\ket{\delta r}$ is paired with the dual $\bra{\tilde{r}}$ rather than with $\bra{r}$. 
To see why, apply $\delta\hGamma$ to a vector $\ket{v}$ of the occupied space. Since $(\hat{I}-\hGamma)\ket{v}=0$, only the first term of Eq.~\eqref{app:eq:dGamma} survives, $\delta\hGamma\ket{v}=(\hat{I}-\hGamma)\sum_r\ket{\delta r}\braket{\tilde{r}}{v}$. The projection of $\ket{v}$ onto the varied occupied space, $(\hGamma+\delta\hGamma)\ket{v}$, therefore differs from $\ket{v}$ by a vector orthogonal to the original occupied space, built from the variation of each orbital weighted by the coefficient of that orbital in $\ket{v}$ i.e. by Eq.~\eqref{app:eq:two_expansions}, the contravariant component $\braket{\tilde{r}}{v}$, not the projection $\braket{r}{v}$.

With $\hFAB$ the derivative of the energy with respect to $\hGamma$, Eq.~\eqref{eq:fock_ab}, and using that $\hFAB$ and $\hGamma$ are Hermitian, the first-order change of the energy is
\begin{equation}
    \delta\EAB=\tr\brac{\hFAB\,\delta\hGamma}
    =\sum_{r}\paren{\braOket{\tilde{r}}{\hFAB(\hat{I}-\hGamma)}{\delta r}+\braOket{\delta r}{(\hat{I}-\hGamma)\hFAB}{\tilde{r}}}
    =2\sum_{r}\braOket{\delta r}{(\hat{I}-\hGamma)\hFAB}{\tilde{r}} ,
    \label{app:eq:dE}
\end{equation}
so that the gradient of the energy with respect to an occupied orbital $\ket{x}$ is $2(\hat{I}-\hGamma)\hFAB\ket{\tilde{x}}$: the Fock operator of the complex acts on the dual of $\ket{x}$, and the result is projected onto the virtual space of the complex.

\paragraph{Stationarity conditions for any number of monomers.}
The orbitals of monomer X are varied subject only to $\braket{x}{x'}=\delta_{xx'}$. The gradient $(\hat{I}-\hGamma)\hFAB\ket{\tilde{x}}$ is orthogonal to the whole occupied space, whereas the gradients of the constraints, $\ket{x'}$, lie in it. The Lagrange multipliers therefore vanish at stationarity, and the condition is
\begin{equation}
    \paren{\hat{I}-\hGamma}\hFAB\ket{\tilde{x}}=0\qquad\forall\,x\in X ,
    \label{app:eq:brillouin_X}
\end{equation}
which is Eq.~\eqref{eq:brillouin_dual} for an arbitrary monomer. Since $\ket{\tilde{x}}=\hQRX{X}\ket{x}$ by Eq.~\eqref{app:eq:QR_action}, and $\hQLX{X}=\hat{I}-\hGamma+(\hGammaX{X})^{\dagger}$, adding to Eq.~\eqref{app:eq:brillouin_X} the vector $(\hGammaX{X})^{\dagger}\hFAB\ket{\tilde{x}}=\sum_{x'}\ket{x'}\braOket{\tilde{x}'}{\hFAB}{\tilde{x}}$, which lies in the occupied space of X, gives the eigenvalue form
\begin{equation}
    \hQLX{X}\,\hFAB\,\hQRX{X}\ket{x}=\sum_{x'\in X}\ket{x'}\lambda_{x'x},
    \qquad
    \lambda_{x'x}=\braOket{\tilde{x}'}{\hFAB}{\tilde{x}} ,
    \label{app:eq:SART_X}
\end{equation}
which for a dimer is Eq.~\eqref{eq:SART_operator_A}. The matrix $\boldsymbol{\lambda}$ is symmetric, and diagonalizing it by a rotation within X gives the canonical form solved in practice. The derivation of Section~\ref{sec:potential} differentiates $\MDD$ with the intra-monomer blocks of $\SMO$ held fixed. This adds to the gradient the vector $(\hGammaX{X})^{\dagger}\hFAB\ket{\tilde{x}}$, which lies in the occupied space of X and is absorbed by the Lagrange multipliers, so the two routes give the same
equations. In the AO basis, $\hQRX{X}$ acts on coefficient vectors as $\MQX{X}=\mathbf{I}-(\MPsart-\MP{X})\SAO$, and Eq.~\eqref{app:eq:SART_X} becomes Eq.~\eqref{eq:SART_matrix_X}.

\paragraph{Gauge freedom of the partition.}
By Eq.~\eqref{app:eq:dGamma}, the changes of the frame that leave $\hGamma$ unchanged are those within the occupied space: rotations among the orbitals of each monomer, which leave each monomer determinant unchanged, and the admixture of occupied orbitals of other monomers followed by re-orthonormalization within the monomer, which changes the monomer determinants but not $\hGamma$. 
For a dimer the latter form a family of dimension $2N_AN_B$ ($N_AN_B$ parameters for admixing B orbitals into A, and as many for the reverse). 
For $N$ monomers its dimension is $\sum_{X\neq Y}N_XN_Y$. 
At a stationary point $(\hat{I}-\hGamma)\hFAB\hGamma=0$, so Eq.~\eqref{app:eq:brillouin_X} holds for every frame of the same $\hGamma$: the SART equations fix the occupied space but not its partition into monomer blocks (Section~\ref{sec:scfmi}).

\subsection{Monomer Density Decomposition in the Dimer}
\label{app:density_decomp}

We show that the monomer densities of Eq.~\eqref{eq:rho_mono} integrate to $N_A$ and $N_B$. Integrating $\rho_A$ and using $\MPsartA=\MPaa+\MPba=\mathbf{A}\MDaa\mathbf{A}^T+\mathbf{B}\MDba\mathbf{A}^T$,
\begin{dmath}
    \int\rho_A(\rr)\,\dr
    = \tr\brac{\MPsartA\,\SAO}
    = \tr\brac{\MDaa\,\mathbf{A}^T\SAO\mathbf{A} + \MDba\,\mathbf{A}^T\SAO\mathbf{B}}
    = \tr\brac{\MDaa + \MDba\MSab}
    = \tr\brac{\paren{\SMO\MDD}_{AA}}
    = N_A 
\end{dmath}
where we used $\mathbf{A}^T\SAO\mathbf{A}=\mathbf{I}_{AA}$ (orthonormality within A), $\mathbf{A}^T\SAO\mathbf{B}=\MSab$, the cyclicity of the trace, $\paren{\SMO\MDD}_{AA}=\MSaa\MDaa+\MSab\MDba$ with $\MSaa=\mathbf{I}_{AA}$, and $\SMO\MDD=\mathbf{I}$. The proof for $\rho_B$ is obtained by exchanging A and B.

\begin{suppinfo}
Notation and antisymmetrizer; layout of the SART one-particle density matrix in dimer- and monomer-centred basis sets and proofs of its properties ($N$-representability, idempotency, monomer densities, metric identities); covariant and contravariant representations and covariant form of the SART equations; orbital forms of the energy, of the electrostatic--exchange energy and of the Landshoff--Murrell terms, with the proof of the generalized Slater rules; derivation of the SART equations from the Lagrangian in the spin-orbitals and from the derivatives of the density matrix with respect to the MO coefficients; formal comparison of the density-matrix and second-quantized formulations; computational details; additional results (energy components of the water dimer, \ce{HCl\cdots NH3}); complete characterization of the SC and Diagonal schemes, including \ce{Mg\bond{...}H2O}.
\end{suppinfo}
\section*{Acknowledgments}
We thank our colleagues {\L}ukasz Rajchel and Andreas Savin for very useful discussions.
We acknowledge the PHYMOL project for funding via the HORIZON-MSCA-2021-DN-01-01 grant, GA number 101073474.
AJM additionally acknowledges UKRI grant EP/X036863/1. This work has received funding from the European Research Council (ERC) under the European Union's Horizon 2020 research and innovation program (grant agreement No 810367), project EMC2 (JPP).
AJM and PZ acknowledge support from the COST Action COSY (CA21101).

\bibliography{references}

\end{document}